\pdfoutput=1 % required by arXiv to force pdflatex processing
\documentclass[sigplan,10pt,cleveref]{acmart}

\AtBeginDocument{%
  }

\setcctype{by-sa}
\setcopyright{cc}
\copyrightyear{2026}
\acmConference[]{}{}{}
\acmDOI{}
\acmISBN{}
\makeatletter
\patchcmd{\maketitle}{{\itshape \acmConference@shortname, \acmConference@venue}\par}{}{}{\PackageWarning{main}{Could not remove conference line}}
\newcommand\removeconferenceheader[1]{%
  \patchcmd#1{\acmConference@shortname, \acmConference@date, \acmConference@venue}{}%
    {\removeconferenceheader#1}{}}
\AtBeginDocument{%
  \removeconferenceheader\ps@standardpagestyle
  \removeconferenceheader\ps@firstpagestyle
  \pagestyle{standardpagestyle}}
\makeatother

\newcommand{\labela}{a}
\newcommand{\textindisplaystyle}{\textstyle}
\graphicspath{{./}{./figures/}}

\usepackage{cleveref}
\usepackage{url}
\usepackage[linesnumbered,ruled,noline,noend]{algorithm2e}
\usepackage{mathpartir}
\usepackage{svg}
\usepackage{fvextra}
\makeatletter
\def\PYG@reset{\let\PYG@it=\relax \let\PYG@bf=\relax%
    \let\PYG@ul=\relax \let\PYG@tc=\relax%
    \let\PYG@bc=\relax \let\PYG@ff=\relax}
\def\PYG@tok#1{\csname PYG@tok@#1\endcsname}
\def\PYG@toks#1+{\ifx\relax#1\empty\else%
    \PYG@tok{#1}\expandafter\PYG@toks\fi}
\def\PYG@do#1{\PYG@bc{\PYG@tc{\PYG@ul{%
    \PYG@it{\PYG@bf{\PYG@ff{#1}}}}}}}
\def\PYG#1#2{\PYG@reset\PYG@toks#1+\relax+\PYG@do{#2}}

\@namedef{PYG@tok@w}{\def\PYG@tc##1{\textcolor[rgb]{0.73,0.73,0.73}{##1}}}
\@namedef{PYG@tok@c}{\let\PYG@it=\textit\def\PYG@tc##1{\textcolor[rgb]{0.24,0.48,0.48}{##1}}}
\@namedef{PYG@tok@cp}{\def\PYG@tc##1{\textcolor[rgb]{0.61,0.40,0.00}{##1}}}
\@namedef{PYG@tok@k}{\let\PYG@bf=\textbf\def\PYG@tc##1{\textcolor[rgb]{0.00,0.50,0.00}{##1}}}
\@namedef{PYG@tok@kp}{\def\PYG@tc##1{\textcolor[rgb]{0.00,0.50,0.00}{##1}}}
\@namedef{PYG@tok@kt}{\def\PYG@tc##1{\textcolor[rgb]{0.69,0.00,0.25}{##1}}}
\@namedef{PYG@tok@o}{\def\PYG@tc##1{\textcolor[rgb]{0.40,0.40,0.40}{##1}}}
\@namedef{PYG@tok@ow}{\let\PYG@bf=\textbf\def\PYG@tc##1{\textcolor[rgb]{0.67,0.13,1.00}{##1}}}
\@namedef{PYG@tok@nb}{\def\PYG@tc##1{\textcolor[rgb]{0.00,0.50,0.00}{##1}}}
\@namedef{PYG@tok@nf}{\def\PYG@tc##1{\textcolor[rgb]{0.00,0.00,1.00}{##1}}}
\@namedef{PYG@tok@nc}{\let\PYG@bf=\textbf\def\PYG@tc##1{\textcolor[rgb]{0.00,0.00,1.00}{##1}}}
\@namedef{PYG@tok@nn}{\let\PYG@bf=\textbf\def\PYG@tc##1{\textcolor[rgb]{0.00,0.00,1.00}{##1}}}
\@namedef{PYG@tok@ne}{\let\PYG@bf=\textbf\def\PYG@tc##1{\textcolor[rgb]{0.80,0.25,0.22}{##1}}}
\@namedef{PYG@tok@nv}{\def\PYG@tc##1{\textcolor[rgb]{0.10,0.09,0.49}{##1}}}
\@namedef{PYG@tok@no}{\def\PYG@tc##1{\textcolor[rgb]{0.53,0.00,0.00}{##1}}}
\@namedef{PYG@tok@nl}{\def\PYG@tc##1{\textcolor[rgb]{0.46,0.46,0.00}{##1}}}
\@namedef{PYG@tok@ni}{\let\PYG@bf=\textbf\def\PYG@tc##1{\textcolor[rgb]{0.44,0.44,0.44}{##1}}}
\@namedef{PYG@tok@na}{\def\PYG@tc##1{\textcolor[rgb]{0.41,0.47,0.13}{##1}}}
\@namedef{PYG@tok@nt}{\let\PYG@bf=\textbf\def\PYG@tc##1{\textcolor[rgb]{0.00,0.50,0.00}{##1}}}
\@namedef{PYG@tok@nd}{\def\PYG@tc##1{\textcolor[rgb]{0.67,0.13,1.00}{##1}}}
\@namedef{PYG@tok@s}{\def\PYG@tc##1{\textcolor[rgb]{0.73,0.13,0.13}{##1}}}
\@namedef{PYG@tok@sd}{\let\PYG@it=\textit\def\PYG@tc##1{\textcolor[rgb]{0.73,0.13,0.13}{##1}}}
\@namedef{PYG@tok@si}{\let\PYG@bf=\textbf\def\PYG@tc##1{\textcolor[rgb]{0.64,0.35,0.47}{##1}}}
\@namedef{PYG@tok@se}{\let\PYG@bf=\textbf\def\PYG@tc##1{\textcolor[rgb]{0.67,0.36,0.12}{##1}}}
\@namedef{PYG@tok@sr}{\def\PYG@tc##1{\textcolor[rgb]{0.64,0.35,0.47}{##1}}}
\@namedef{PYG@tok@ss}{\def\PYG@tc##1{\textcolor[rgb]{0.10,0.09,0.49}{##1}}}
\@namedef{PYG@tok@sx}{\def\PYG@tc##1{\textcolor[rgb]{0.00,0.50,0.00}{##1}}}
\@namedef{PYG@tok@m}{\def\PYG@tc##1{\textcolor[rgb]{0.40,0.40,0.40}{##1}}}
\@namedef{PYG@tok@gh}{\let\PYG@bf=\textbf\def\PYG@tc##1{\textcolor[rgb]{0.00,0.00,0.50}{##1}}}
\@namedef{PYG@tok@gu}{\let\PYG@bf=\textbf\def\PYG@tc##1{\textcolor[rgb]{0.50,0.00,0.50}{##1}}}
\@namedef{PYG@tok@gd}{\def\PYG@tc##1{\textcolor[rgb]{0.63,0.00,0.00}{##1}}}
\@namedef{PYG@tok@gi}{\def\PYG@tc##1{\textcolor[rgb]{0.00,0.52,0.00}{##1}}}
\@namedef{PYG@tok@gr}{\def\PYG@tc##1{\textcolor[rgb]{0.89,0.00,0.00}{##1}}}
\@namedef{PYG@tok@ge}{\let\PYG@it=\textit}
\@namedef{PYG@tok@gs}{\let\PYG@bf=\textbf}
\@namedef{PYG@tok@ges}{\let\PYG@bf=\textbf\let\PYG@it=\textit}
\@namedef{PYG@tok@gp}{\let\PYG@bf=\textbf\def\PYG@tc##1{\textcolor[rgb]{0.00,0.00,0.50}{##1}}}
\@namedef{PYG@tok@go}{\def\PYG@tc##1{\textcolor[rgb]{0.44,0.44,0.44}{##1}}}
\@namedef{PYG@tok@gt}{\def\PYG@tc##1{\textcolor[rgb]{0.00,0.27,0.87}{##1}}}
\@namedef{PYG@tok@err}{\def\PYG@bc##1{{\setlength{\fboxsep}{\string -\fboxrule}\fcolorbox[rgb]{1.00,0.00,0.00}{1,1,1}{\strut ##1}}}}
\@namedef{PYG@tok@kc}{\let\PYG@bf=\textbf\def\PYG@tc##1{\textcolor[rgb]{0.00,0.50,0.00}{##1}}}
\@namedef{PYG@tok@kd}{\let\PYG@bf=\textbf\def\PYG@tc##1{\textcolor[rgb]{0.00,0.50,0.00}{##1}}}
\@namedef{PYG@tok@kn}{\let\PYG@bf=\textbf\def\PYG@tc##1{\textcolor[rgb]{0.00,0.50,0.00}{##1}}}
\@namedef{PYG@tok@kr}{\let\PYG@bf=\textbf\def\PYG@tc##1{\textcolor[rgb]{0.00,0.50,0.00}{##1}}}
\@namedef{PYG@tok@bp}{\def\PYG@tc##1{\textcolor[rgb]{0.00,0.50,0.00}{##1}}}
\@namedef{PYG@tok@fm}{\def\PYG@tc##1{\textcolor[rgb]{0.00,0.00,1.00}{##1}}}
\@namedef{PYG@tok@vc}{\def\PYG@tc##1{\textcolor[rgb]{0.10,0.09,0.49}{##1}}}
\@namedef{PYG@tok@vg}{\def\PYG@tc##1{\textcolor[rgb]{0.10,0.09,0.49}{##1}}}
\@namedef{PYG@tok@vi}{\def\PYG@tc##1{\textcolor[rgb]{0.10,0.09,0.49}{##1}}}
\@namedef{PYG@tok@vm}{\def\PYG@tc##1{\textcolor[rgb]{0.10,0.09,0.49}{##1}}}
\@namedef{PYG@tok@sa}{\def\PYG@tc##1{\textcolor[rgb]{0.73,0.13,0.13}{##1}}}
\@namedef{PYG@tok@sb}{\def\PYG@tc##1{\textcolor[rgb]{0.73,0.13,0.13}{##1}}}
\@namedef{PYG@tok@sc}{\def\PYG@tc##1{\textcolor[rgb]{0.73,0.13,0.13}{##1}}}
\@namedef{PYG@tok@dl}{\def\PYG@tc##1{\textcolor[rgb]{0.73,0.13,0.13}{##1}}}
\@namedef{PYG@tok@s2}{\def\PYG@tc##1{\textcolor[rgb]{0.73,0.13,0.13}{##1}}}
\@namedef{PYG@tok@sh}{\def\PYG@tc##1{\textcolor[rgb]{0.73,0.13,0.13}{##1}}}
\@namedef{PYG@tok@s1}{\def\PYG@tc##1{\textcolor[rgb]{0.73,0.13,0.13}{##1}}}
\@namedef{PYG@tok@mb}{\def\PYG@tc##1{\textcolor[rgb]{0.40,0.40,0.40}{##1}}}
\@namedef{PYG@tok@mf}{\def\PYG@tc##1{\textcolor[rgb]{0.40,0.40,0.40}{##1}}}
\@namedef{PYG@tok@mh}{\def\PYG@tc##1{\textcolor[rgb]{0.40,0.40,0.40}{##1}}}
\@namedef{PYG@tok@mi}{\def\PYG@tc##1{\textcolor[rgb]{0.40,0.40,0.40}{##1}}}
\@namedef{PYG@tok@il}{\def\PYG@tc##1{\textcolor[rgb]{0.40,0.40,0.40}{##1}}}
\@namedef{PYG@tok@mo}{\def\PYG@tc##1{\textcolor[rgb]{0.40,0.40,0.40}{##1}}}
\@namedef{PYG@tok@ch}{\let\PYG@it=\textit\def\PYG@tc##1{\textcolor[rgb]{0.24,0.48,0.48}{##1}}}
\@namedef{PYG@tok@cm}{\let\PYG@it=\textit\def\PYG@tc##1{\textcolor[rgb]{0.24,0.48,0.48}{##1}}}
\@namedef{PYG@tok@cpf}{\let\PYG@it=\textit\def\PYG@tc##1{\textcolor[rgb]{0.24,0.48,0.48}{##1}}}
\@namedef{PYG@tok@c1}{\let\PYG@it=\textit\def\PYG@tc##1{\textcolor[rgb]{0.24,0.48,0.48}{##1}}}
\@namedef{PYG@tok@cs}{\let\PYG@it=\textit\def\PYG@tc##1{\textcolor[rgb]{0.24,0.48,0.48}{##1}}}

\def\PYGZus{\char`\_}

\def\PYGZlt{\char`\<}
\def\PYGZgt{\char`\>}

\def\PYGZhy{\char`\-}

\makeatother
\DefineVerbatimEnvironment{MintedVerbatim}{Verbatim}{fontsize=\small}
\usepackage{tikz}
\usetikzlibrary{positioning,arrows.meta,fit,calc}

\definecolor{otblue}{HTML}{0072B2}
\definecolor{otorange}{HTML}{E69F00}
\definecolor{otteal}{HTML}{009E73}
\definecolor{otpurple}{HTML}{CC79A7}
\definecolor{otgray}{HTML}{5A5A5A}

\SetKwBlock{Loop}{loop}{end}
\SetKwProg{FixpointDef}{Fixpoint}{ $:=$}{end}
\SetKwProg{FunctionDef}{Definition}{ $:=$}{end}
\SetKwSwitch{Match}{MatchCaseUnused}{MatchOtherUnused}{match}{with}{}{\_}{}{end}
\SetKwIF{MatchCase}{ElseIfUnused}{ElseUnused}{case}{$\Rightarrow$}{}{}{end}
\makeatletter
\let\oldnl\nl% Store \nl in \oldnl
\newcommand{\nonl}{\renewcommand{\nl}{\let\nl\oldnl}}
\makeatother

\newcommand{\defname}[1]{\emph{#1}}

\newcommand{\GenBigO}{\mathcal{O}}
\newcommand{\BigO}{\mathcal{O}}
\newcommand{\boundin}{\,.\,}
\newcommand{\boundinbigo}{::}
\newcommand{\equalswide}{\mathrel{\,\,{=}\,\,}}

\newcommand{\Prop}{\mathop{\mathit{Prop}}}

\newcommand{\timed}{\mathit{timed}}
\newcommand{\return}{\mathit{ret}}
\newcommand{\bind}{\mathit{bind}}
\newcommand{\projvalue}{\mathit{val}}
\newcommand{\projtime}{\mathit{time}}
\newcommand{\pluseq}[1]{\ensuremath{%
    \raisebox{0.3ex}{\scalebox{0.68}{%
        \ensuremath{{+}{=}}%
    }}\,%
    #1%
    ;%
}}
\newcommand{\wrap}{\ensuremath{%
    \mathop{{<}\hspace{-0.34em}{=}\hspace{-0.15em}{=}\hspace{0.15em}}%
}}
\newcommand{\cf}{h} % complexity function
\newcommand{\sm}{m} % size measure, i.e., of type t -> nat
\newcommand{\tx}{\mathit{tx}} % timed value, i.e., of type timed(t)
\newcommand{\uf}{f} % untimed algorithm, i.e., of type t -> u
\newcommand{\tf}{\mathit{tf}} % timed function/algorithm, i.e., of type t -> timed(u)
\newcommand{\tc}{g} % time-counting function, i.e., of type t -> nat

\newcommand{\States}{\mathit{S}}
\newcommand{\AP}{\mathit{AP}}

\newcommand{\Labeling}{\mathit{L}}
\newcommand{\Actions}{\mathit{Act}}

\newcommand{\transitionfunction}{(\mathord{\rightarrow})} %\mathord to avoid linebreak issues
\newcommand{\transition}[1]{\xrightarrow{#1}}
\newcommand{\neighborhood}{N}
\newcommand{\outgoinglabels}{\mathcal{L}}
\newcommand{\outgoingdegree}{\deg}
\newcommand{\stronglybisimilar}{\sim}

\newcommand{\inducedrelation}[1]{\equiv_{#1}}
\newcommand{\partitionedset}[1]{\bigcup #1}
\newcommand{\partitionedsetequiv}[2]{\bigcup #1 = \bigcup #2}
\newcommand{\refinesstrictly}{<}
\newcommand{\refines}{\leq}
\newcommand{\Inv}[2]{\mathit{Inv}_{#1} \left( #2 \right)}

\newcommand{\bytewidth}{\mathrm{bw}}

\newtheorem{assumption}{Assumption}
\newtheorem{fact}{Fact}

\crefname{appcnt}{Appendix}{Appendices}
\crefname{algocf}{Algorithm}{Algorithms}
\crefname{algocfline}{Algorithm}{Algorithms}

\begin{document}

\title{Methods for Machine-Checked Time Complexity Applied to a Bisimulation Algorithm}

\author{Emilia Huynen}
\orcid{0009-0002-1260-7427}
\affiliation{%
  \institution{Department of Mathematics \& Computer Science, Eindhoven University of Technology}
  \city{Eindhoven}
  \country{The Netherlands}
}

\author{Herman Geuvers}
\orcid{0000-0003-2522-2980}
\affiliation{%
  \institution{iCIS, Faculty of Science, Radboud University Nijmegen}
  \city{Nijmegen}
  \country{The Netherlands}}
\affiliation{%
  \institution{Department of Mathematics \& Computer Science, Eindhoven University of Technology}
  \city{Eindhoven}
  \country{The Netherlands}}
\email{herman@cs.nl}

\author{Jeroen J.A. Keiren}
\orcid{0000-0002-5772-9527}
\affiliation{%
  \institution{Department of Mathematics \& Computer Science, Eindhoven University of Technology}
  \city{Eindhoven}
  \country{The Netherlands}
}
\email{j.j.a.keiren@tue.nl}

\begin{abstract}
Proof assistants like Rocq are increasingly used to prove time
complexity of algorithms, in addition to their functional
correctness. Most machine-checked time complexity proofs have been
written for small fundamental algorithms like sorting and search tree
operations.  With few exceptions, these do not involve applied
algorithms that depend on dozens of subroutines or data structures,
where we need to automate and compose complexity lemmas.

In the present paper we formalize asymptotic complexity (big-O) in
Rocq for algorithms that depend on several parameters, and develop
tactic-based methods for complexity proofs on top of it.  The
algorithms are written in a monadic style, using a time monad to
account for the cost of computation steps. So, the original algorithm
is ``lifted'' to a timed algorithm by annotating the code with
``costs''. The proof tactics allow us, for non-recursive code, to
abstract away constants and stay at the level of big-O
notation. Recursive functions are handled with the classical
substitution method. For the non-recursive portions of an algorithm's
call graph, which typically make up the majority of it, a proof can
therefore stay entirely at the level of big-O; only at recursive
definitions, where an exact cost is needed to make the induction go
through, must one return to concrete constants.

We demonstrate the methods on a complete implementation of the
Kanellakis-Smolka partition-refinement algorithm for strong
bisimulation equivalence on Mixed Kripke Structures. In Gallina (the
Rocq programming language), this is an algorithm of a few hundred
lines whose time-complexity proof comprises around sixty lemmas.

\end{abstract}

\maketitle

\section{Introduction}
\label{section:introduction}

The correctness and time complexity of data structures and algorithms are usually proven using pen-and-paper~\cite{introduction_to_algorithms_3rd_edition}.
As algorithms grow more complicated, these proofs become long and complex, and require a lot of bookkeeping to keep track of all the necessary details.
It is difficult for a human to do these proofs correctly, and even more difficult for another human to verify them.
Machine-checked proofs, written in proof assistants like Rocq~\cite{the_rocq_proof_assistant}, Lean~\cite{the_lean_4_theorem_prover_and_programming_language}, and Isabelle~\cite{DBLP:conf/tphol/WenzelPN08}, offer a solution to these problems by providing an environment that keeps track of the open proof obligations, and checks each proof step.
Various correctness proofs have been successfully formalized in proof assistants~\cite{DBLP:books/daglib/0034962,formal_certification_of_a_compiler_back_end}, and a growing number of works formalize time complexity as well, as we discuss below.

Proof assistants like Rocq do not have a built-in mechanism for reasoning about running time or time complexity, but there are several proposals in the literature for dealing with time complexity~\cite{lightweight_semiformal_time_complexity_analysis_for_purely_functional_data_structures,a_coq_library_for_internal_verification_of_running_times,a_fistful_of_dollars_formalizing_asymptotic_complexity_claims_via_deductive_program_verification,ZhanHaslbeck2018,HaslbeckLammich2019,HaslbeckLammich2022}.
These methods have been applied to prove time complexity of various algorithms such as Braun tree operations~\cite{a_coq_library_for_internal_verification_of_running_times}, sorting algorithms~\cite{a_machine_checked_proof_of_the_average_case_complexity_of_quicksort_in_coq,ZhanHaslbeck2018,HaslbeckLammich2019,Lammich2020,HaslbeckLammich2022}, operations on dynamic arrays~\cite{HaslbeckLammich2022},  Bellman-Ford~\cite{a_fistful_of_dollars_formalizing_asymptotic_complexity_claims_via_deductive_program_verification}.
With the exception of \cite{gueneau2019formal}, which analyses the complexity of a cycle detection algorithm, these formalizations are limited to relatively small, fundamental algorithms.

Large algorithms often depend on auxiliary data structures and subprocedures with their own time complexity.
We need to be able to \emph{compose} time complexity proofs of these auxiliary components, similarly to how correctness proofs of large systems such as CompCert and VST are built by composing proofs of their components~\cite{formal_certification_of_a_compiler_back_end,DBLP:books/daglib/0034962}.
With the exception of \cite{gueneau2019formal}, composing time-complexity proofs in this way across many subprocedures remains underexplored.

In this paper we formalize multivariate asymptotic complexity in Rocq and build proof methods around it that target this composition problem.
Their core is a set of inference rules, mechanized as Rocq tactics, that combine the complexity lemmas of subprocedures while reasoning only about big-O statements. Explicit cost constants are needed only where the rules cannot help, primarily at recursive definitions.
This is different from the time-credit and cost-synthesis approaches of~\cite{MevelJourdanPottier_2019,a_fistful_of_dollars_formalizing_asymptotic_complexity_claims_via_deductive_program_verification,gueneau2019formal,HaslbeckLammich2019,HaslbeckLammich2022}, which record and compute exact costs and pass to big-O only at the end.
We demonstrate the methods on the Kanellakis-Smolka algorithm~\cite{ccs_expressions_finite_state_processes_and_three_problems_of_equivalence} for computing strong bisimilarity on Labelled Transition Systems (LTSs)~\cite{a_calculus_of_communicating_systems,concurrency_and_automata_on_infinite_sequences}, which runs in $\BigO(m \cdot n)$ time for $n$ states and $m$ transitions.
We give a full Rocq implementation, prove it correct, and use our methods for its time-complexity proof.
In scale this case study is comparable to the cycle-detection algorithm of~\cite{gueneau2019formal}, but we treat it in the direct approach and stay at the level of big-O for its non-recursive parts.

Rocq includes a functional programming language, so one can write a functional algorithm, prove it correct, and extract this verified Rocq code to a programming language such as Haskell or OCaml.
We do not use the extraction facility in our work, because we want to verify the correctness and time complexity of existing algorithms for bisimilarity checking, which are typically written in pseudo code and implemented in a language like C++.
Therefore our algorithms in Rocq reflect the pseudo code as well.

\paragraph{Contributions and Outline.}
\begin{enumerate}
    \item We give a Rocq formalization of multivariate big-O (in the spirit of Howell's ``big-O$_\exists$'' \cite{on_asymptotic_notation_with_multiple_variables}) for cost functions on arbitrary input types, combining a size measure with an input predicate (\Cref{section:time_complexity}).

    \item We give derivation rules for big-O time-complexity claims and automate them with Rocq tactics. These rules stay entirely at the level of big-O but apply only to non-recursive program structure; for recursive functions we show how the classical ``substitution method'' can be used flexibly in Rocq, and how the two combine. This means that exact cost constants are only needed where the rule-based method does not apply, namely at recursive definitions.

    \item We implement the graph and partition data structures used by the Kanellakis-Smolka algorithm, and prove correctness and time complexity of their operations.

    \item We implement the Kanellakis-Smolka algorithm and establish its correctness, and apply the aforementioned techniques to prove its time complexity.
\end{enumerate}
\noindent
Proofs in this paper are only sketched.
A full Rocq formalization is publicly available~\cite{rocq_code_time_complexity_2026}.

Related work is discussed in \Cref{section:related_work} while \Cref{section:preliminaries} gives preliminaries on Mixed Kripke Structures. We discuss writing timed algorithms and complexity properties in Rocq in \Cref{section:formalization_of_timed_algorithms}, and proving methods in
\Cref{section:methods_for_complexity_analysis}. In \Cref{section:running_time_model} we fix the running time model.
\Cref{section:bisimulation_and_partitions} introduces strong bisimulation and partitions, which we use to apply our methods to the Kanellakis-Smolka algorithm in \Cref{section:formalization_of_kanellakis_smolka_algorithm} and \Cref{section:complexity_of_ks}; we conclude in \Cref{section:conclusion}.

\section{Related Work}
\label{section:related_work}

\paragraph{Running Time in the Rocq Proof Assistant.}
Algorithms in Rocq, and the proofs about them, follow one of two approaches.
In the \defname{direct approach} (a shallow embedding), the algorithm is written directly in Rocq's purely functional language Gallina and reasoned about in Rocq's proof language.
In the \defname{embedded language approach} (a deep embedding), one instead defines the syntax and semantics of a programming language inside the proof assistant, writes the algorithm in it, and proves correctness using Hoare or separation logic~\cite{separation_logic_a_logic_for_shared_mutable_data_structures}; this allows imperative data structures such as arrays that functional languages lack, at the cost of reasoning through a program logic rather than ordinary Rocq propositions.
Frameworks like Iris~\cite{iris_from_the_ground_up_a_modular_foundation_for_higher_order_concurrent_separation_logic} and CFML~\cite{Chargueraud_2011} follow this approach.
Neither approach has a built-in mechanism for describing running time, but both have been extended to accommodate for it.

In the direct approach, the return type of an algorithm in Gallina can be modified to use a \emph{time monad} to track the running time~\cite{lightweight_semiformal_time_complexity_analysis_for_purely_functional_data_structures,a_coq_library_for_internal_verification_of_running_times,a_machine_checked_proof_of_the_average_case_complexity_of_quicksort_in_coq}.
Time annotations have to be manually added to algorithms to account for the execution steps.
This step counting code remains when extracting functional programs, e.g.\ in OCaml or Haskell, unless more complex time monads are used~\cite{a_coq_library_for_internal_verification_of_running_times}, or the algorithm is made generic over the time monad~\cite{a_machine_checked_proof_of_the_average_case_complexity_of_quicksort_in_coq}.
The direct approach in Rocq has been used to establish worst case time complexity of sorting algorithms and balanced trees~\cite{lightweight_semiformal_time_complexity_analysis_for_purely_functional_data_structures,a_coq_library_for_internal_verification_of_running_times}, as well as average-case time complexity of quicksort~\cite{a_machine_checked_proof_of_the_average_case_complexity_of_quicksort_in_coq}.

In the embedded language approach, separation logic has been extended with ``time credits'', an idea originally due to Atkey~\cite{amortised_resource_analysis_with_separation_logic} and developed further and applied successfully to case studies in~\cite{ChargueraudPottier_2019,MevelJourdanPottier_2019,a_fistful_of_dollars_formalizing_asymptotic_complexity_claims_via_deductive_program_verification,gueneau2019formal}.
This makes the running time part of the language semantics, eliminating the need for manual time annotations.
The embedded language approach in Rocq has been used to prove the time complexity of sorting and dynamic programming algorithms~\cite{amortised_resource_analysis_with_separation_logic}, the amortized complexity of a union-find data structure~\cite{ChargueraudPottier_2019}, the complexity of binary search~\cite{a_fistful_of_dollars_formalizing_asymptotic_complexity_claims_via_deductive_program_verification} and the complexity of a cycle detection algorithm~\cite{gueneau2019formal}.

\paragraph{Running Time in Other Proof Assistants.}
In Dafny~\cite{DBLP:journals/software/Leino17} the direct approach has been used to prove the complexity of binary search~\cite{verifying_time_complexity_of_binary_search_using_dafny}.
In Isabelle~\cite{DBLP:conf/tphol/WenzelPN08}, a series of works on ``time-aware Imperative/HOL'' prove functions correct together with their complexity by Hoare-style reasoning, e.g.\ median-of-medians selection and splay trees~\cite{ZhanHaslbeck2018}.
Combined with the ``separation logic with time credits'' approach of~\cite{ChargueraudPottier_2019}, this has been used to analyze Kruskal's minimum spanning tree and the Edmonds-Karp algorithm~\cite{HaslbeckLammich2019,HaslbeckLammich2022}. Introsort was analyzed down to its LLVM intermediate representation~\cite{HaslbeckLammich2022}.

\paragraph{Composing and Structuring Complexity Proofs.}
The reasoning rules and Rocq tactics of Gu\'eneau, Chargu\'eraud and Pottier~\cite{ChargueraudPottier_2019,a_fistful_of_dollars_formalizing_asymptotic_complexity_claims_via_deductive_program_verification,Gueneau2019} are the closest to ours. They present reasoning rules for specifications in separation logic in the CFML library~\cite{Chargueraud_2011}, where the separation logic formulas includes ``costs''. Inversion of the rules then synthesizes a cost function; these rules are not on the level of big-O, but on the concrete cost-level.
Composing the costs of subprocedures has also been studied in Isabelle, without staying at the level of big-O: the refinement framework of Haslbeck and Lammich~\cite{HaslbeckLammich2019} carries a cost through each refinement step alongside the data, and Abdulaziz and Ammer~\cite{AbdulazizAmmer2024} use locales that abstract over the costs of an algorithm's operations.
The textbook of Nipkow~\cite{Nipkow2025} similarly verifies functional algorithms and their running time in Isabelle, modeling cost with an explicit timing function for each definition and composing these exact costs.

\paragraph{Formalizing Asymptotic Complexity.}
The formalization of asymptotic complexity (big-O notation) over one variable in Rocq is fairly straightforward, but does not easily generalize to multiple variables over arbitrary types~\cite{on_asymptotic_notation_with_multiple_variables,Gueneau2019}.
Rosendahl~\cite{automatic_complexity_analysis} informally defines a generalization where a time-counting function $f$ has complexity $\BigO(h)$ w.r.t. size measure $\sm$ if $f$ has a \emph{time bound function} $g$ for that measure such that $g = \BigO(h)$, and for all inputs $x$, $f(x) \leq g(\sm(x))$.

Another approach parameterizes big-O notation with \defname{filters}, that restrict the inputs to ones that are ``large enough''~\cite{Holzl_Immler_Huffman_2013,Affeldt_Cohen_Rouhling_2018}; they have been used to state big-O bounds of programs in Rocq~\cite{a_fistful_of_dollars_formalizing_asymptotic_complexity_claims_via_deductive_program_verification,Gueneau2019}.
In our notion of generic asymptotic complexity we combine size measures with input predicates, which play a similar role to filters.
For positive functions our \Cref{definition:asymptotic_bound} coincides with the multivariate ``big-O$_\exists$'' of Howell~\cite{on_asymptotic_notation_with_multiple_variables}, dropping the usual threshold $\vec{n} \ge \vec{n}_0$ thanks to positivity.
Howell shows that no multivariate big-O enjoys all of his desirable properties; ours does not satisfy his domination rule (Property~3): from $\cf_1 \le \cf_2$ holding only for large inputs one cannot conclude $\BigO(\cf_1) \subseteq \BigO(\cf_2)$, since e.g.\ $n + 1 = \BigO(n + 1)$ but $n + 1 \neq \BigO(m \cdot n + 1)$, as $m \cdot n + 1 = 1$ when $m = 0$.
Input predicates recover such inclusions: under $m \ge 1$ we have $n + 1 \le m \cdot n + 1$ throughout, so $n + 1 = \BigO(m, n \mid m \ge 1 \boundinbigo m \cdot n + 1)$; this is why our complexity bounds carry preconditions such as $m, n \ge 1$ (\Cref{lemma:kanellakis_smolka_time_complexity}).

Avigad and Donnelly~\cite{AvigadDonnelly_2004,AvigadDonnelly_2007} formalize single-variable big-O and its algebra in Isabelle, but without relating it to a program calculus. More recent work on asymptotic-reasoning includes~\cite{Affeldt_Cohen_Rouhling_2018} in Rocq and in particular Eberl's \texttt{real\_asymp}~\cite{Eberl2019,Eberl2021} in Isabelle: it automatically proves asymptotic properties of
closed-form real-valued functions.

\paragraph{Bisimulation Algorithms.}
Many behavioral equivalences compare systems modeled as Labelled Transition Systems (LTSs)~\cite{DBLP:conf/concur/Glabbeek93,DBLP:books/el/01/Glabbeek01}; the strongest is \emph{strong bisimulation}~\cite{a_calculus_of_communicating_systems,concurrency_and_automata_on_infinite_sequences}. Similar notions exist for Kripke Structures (KSs)~\cite{characterizing_finite_kripke_structures_in_propositional_temporal_logic}.

Most bisimulation algorithms are \emph{partition refinement} algorithms, see~\cite{the_algorithmics_of_bisimilarity,equivalence_and_preorder_checking_for_finite_state_systems} for an overview.
The Kanellakis-Smolka algorithm~\cite{ccs_expressions_finite_state_processes_and_three_problems_of_equivalence} is the most basic, and runs in time $\BigO(m \cdot n)$ for an LTS with $n$ states and $m$ transitions.
We analyze this algorithm in this paper.
More efficient algorithms use the principle of \emph{process-the-smaller-half} to attain a logarithmic factor.
This idea is due to Hopcroft's algorithm for deciding language equivalence of deterministic finite automata~\cite{describing_an_algorithm_by_hopcroft,an_n_log_n_algorithm_for_minimizing_states_in_a_finite_automaton}, which runs in $\BigO(\alpha \cdot n \cdot \log(n))$ time for an automaton with $\alpha$ transition labels and $n$ states.
The Paige-Tarjan algorithm~\cite{three_partition_refinement_algorithms} decides bisimilarity for KSs in $\BigO(m \cdot \log(n))$ using this principle.
This has been adapted to LTSs~\cite{bisimilarity_minimization_in_o_m_log_n_time,efficient_minimization_of_dfas_with_partial_transition_functions}.

The Kanellakis-Smolka algorithm forms the basis of an $\BigO(m \cdot n)$ algorithm for weak behavioral equivalences such as branching and stuttering bisimilarity~\cite{an_efficient_algorithm_for_branching_bisimulation_and_stuttering_equivalence}, which has recently been modified to run in $\BigO(m \cdot \log(n))$ time using the ideas from Paige and Tarjan~\cite{a_state_based_o_m_log_n_partitioning_algorithm_for_branching_bisimilarity,an_o_m_log_n_algorithm_for_computing_stuttering_equivalence_and_branching_bisimulation,an_o_m_log_n_algorithm_for_branching_bisimilarity_on_labelled_transition_systems}.

\section{Preliminaries} %Section 4
\label{section:preliminaries}
Finite state spaces are usually represented using directed graphs, either as Labeled Transition Systems (LTSs)~\cite{formal_verification_of_parallel_programs}, which are edge-labeled, or as Kripke Structures (KSs)~\cite{semantical_considerations_on_modal_logic}, which are state-labeled.
Mixed Kripke Structures (MKSs) generalize both by allowing edge as well as state labels.
We introduce MKSs already here because the out-degree notation they provide is used in the running examples of \Cref{section:formalization_of_timed_algorithms,section:methods_for_complexity_analysis}; the bisimulation and partition notions needed for the Kanellakis-Smolka algorithm itself follow later, in \Cref{section:bisimulation_and_partitions}, immediately before the algorithm.
For details see, e.g.,~\cite{the_algorithmics_of_bisimilarity,semantical_considerations_on_modal_logic,a_calculus_of_communicating_systems}.
\begin{definition}[MKS]
\label[definition]{definition:mks}
    A \defname{Mixed Kripke Structure} is a tuple $G = (\States, \AP, \Actions, \transitionfunction, \Labeling)$ where:
    \begin{itemize}
        \item $\States$ is a finite set of states (the vertices of the graph),
        \item $\AP$ is a finite, possibly empty set of atomic propositions, used as state labels,
        \item $\Actions$ is a finite set of actions, used as transition labels,
        \item $\transitionfunction : 2^{\States \times \Actions \times \States}$ is the transition relation (the labeled edges of the graph)
        \item $\Labeling : \States \rightarrow 2^{\AP}$ is the state labeling, associating each state with a set of atomic propositions.
    \end{itemize}

    We write $s \transition{a}_G t$ for $(s, a, t) \in \transitionfunction$.
    For a set $U \subseteq \States$, we write $s \transition{a}_G U$ as a shorthand for $s \transition{a}_G t$ for some $t \in U$.
    We define $\outgoinglabels_G(s) := \{ a \in \Actions \mid s \transition{a} \States \}$ for the set of outgoing labels of a state,
    $\neighborhood_G(s, a) := \{ t \in \States \mid s \transition{a}_G t \}$ for the neighborhood, $\outgoingdegree_G(s, a) := |\neighborhood_G(s, a)|$ for the out-degree w.r.t. to a given action, and
    $\outgoingdegree_G(s) := \sum_{a \in \Actions} \outgoingdegree_G(s, a)$ for the total out-degree.
    We write $m_G := \sum_{s \in \States} \outgoingdegree_G(s)$ for the number of transitions and
    $n_G := |\States|$ for the number of states.
    When $G$ is clear from the context, we typically omit the subscript.
\end{definition}

\section{Formalization of Timed Algorithms}
\label{section:formalization_of_timed_algorithms}

The direct approach allows a workflow of writing a normal Gallina version of an algorithm, proving its functional correctness, and then worrying about running time. We prefer it for our purpose, because it is simple and separates concerns.
In this section, we formalize running time in the direct approach in Rocq.

\subsection{Time Complexity}
\label{section:time_complexity}

We define asymptotic complexity for functions on natural numbers and generalize this later to algorithms on arbitrary types.
Realistically, most statements about complexity only concern monotonic, non-zero functions, so we restrict attention to those.
We also assume that the input types for such functions are (vectors of) natural numbers, rather than integers or reals.
This simplifies complexity proofs in Rocq since multiplication is monotonic on natural numbers but not on integers or reals, see \Cref{section:substitution_method}.
\begin{definition}[Complexity Function]
\label[definition]{definition:complexity_function}
    Let $d : \mathbb{N}$ be the input dimension.
    A function $\cf : \mathbb{N}^d \rightarrow \mathbb{N}$ is a \defname{complexity function} if:
    \begin{itemize}
        \item for all $\vec{n} : \mathbb{N}^d$, we have $\cf(\vec{n}) > 0$ (positivity), and
        \item for all $\vec{n}, \vec{m} : \mathbb{N}^d$, we have that $\vec{n} \leq_{p} \vec{m}$ implies $\cf(\vec{n}) \leq \cf(\vec{m})$ (monotonicity).
    \end{itemize}
    Here, $\leq_{p}$, defined by $\vec{n} \leq_{p} \vec{m} := \left( \forall i \in [0, d) \boundin n_i \leq m_i \right)$,  is the product order.
\end{definition}

This definition is general enough that it includes all commonly used complexity functions, such as polynomials (which can be made nonzero by adding $+ 1$), logarithms (if made to return a natural number by rounding), exponentials, and others.
Complexity functions are also closed under function addition, multiplication, and composition.

We define asymptotic upper bounds (big-O) as a partial order on complexity functions.
\begin{definition}[Asymptotic Bound]
\label[definition]{definition:asymptotic_bound}
    Let $\cf, \cf' : \mathbb{N}^d \rightarrow \mathbb{N}$ be two complexity functions.
    Then $\cf$ is \defname{asymptotically upper-bounded} by $\cf'$, written $\cf = \GenBigO(\cf')$, if there exists a constant $c : \mathbb{N}$ such that for all $\vec{n} : \mathbb{N}^d$ we have $\cf(\vec{n}) \leq c \cdot \cf'(\vec{n})$.
\end{definition}

Other definitions of asymptotic upper bounds for one variable also require that $c > 0$, and only require the condition to be true if $n \geq n_0$ for some $n_0$~\cite{on_asymptotic_notation_with_multiple_variables,Gueneau2019}.
Due to the fact that our complexity functions are positive and about natural numbers, we do not need those refinements.
These simplifications make the generalization to higher dimensions and other domains very easy, whereas in complexity analysis on unrestricted real functions, the $\vec{n} \geq \vec{n}_0$ precondition does not automatically generalize to multiple dimensions, as there is no obvious ordering $\geq$ on vectors.

Most algorithms operate on non-numeric inputs, so we need to generalize our definition of asymptotic complexity to functions with arbitrary domains.
To do so, first we observe that we can decompose the function in a complexity statement into (1) a \defname{size measure} and (2) a complexity function as defined in \Cref{definition:complexity_function}.
For instance, a breadth-first search algorithm takes a graph $G : \mathbb{G}$ as input parameter, and has complexity $\BigO(|E(G)| + |V(G)| + 1)$, where $E$ denotes the set of edges and $V$ denotes the set of vertices.
We consider $|E(G)|$ and $|V(G)|$ to be the two \defname{complexity function arguments}, so our size measure is $\sm : \mathbb{G} \rightarrow \mathbb{N}^2$ defined as $\sm(G) := (|E(G)|, |V(G)|)$.
The complexity function, which transforms its arguments into a single natural number, is the function $\cf : \mathbb{N}^2 \rightarrow \mathbb{N}$ defined as $\cf(n_1, n_2) := n_1 + n_2 + 1$, which is positive and monotonic.

The second observation is that the worst-case complexity of an algorithm may depend on restrictions on the input.
For instance, a lookup in a binary search tree with $n$ elements has worst-case complexity $\BigO(n)$, but this reduces to $\BigO(\log(n))$ if the tree is balanced.

We incorporate these two elements to define generic asymptotic complexity.
The definition expresses that ``$\tc$ takes $\BigO(\cf(\sm(x)))$ time provided that $P(x)$''.
\begin{definition}[Generic Asymptotic Bound]
\label[definition]{definition:generic_asymptotic_bound}
    Let $t$ be a fixed input type, $d : \mathbb{N}$ the input dimension, $\tc : t \rightarrow \mathbb{N}$ a function, $\cf : \mathbb{N}^d \rightarrow \mathbb{N}$ a complexity function, $\sm : t \rightarrow \mathbb{N}^d$ a size measure, and $P : t \rightarrow \Prop$ an input predicate.

    We say $\tc$ is \defname{asymptotically upper-bounded} by $\cf$ with respect to $\sm$ under condition $P$, written $\tc = \GenBigO(x \mid P(x) \boundinbigo \cf(\sm(x)))$, if there exists $c : \mathbb{N}$ such that for all $x : t$ with $P(x)$ we have $\tc(x) \leq c \cdot \cf(\sm(x))$.
\end{definition}
We omit the $P(x)$ clause if $P(x) = \mathit{True}$.
If $t$ is a tuple type, so $\tc : t_1 \times \dots \times t_n \rightarrow \mathbb{N}$, we can write out the parameters like $\tc = \GenBigO(x_1, \dots, x_n \mid P(x_1, \dots, x_n) :: \cf(\sm(x_1, \dots, x_n)))$.
Note that for $t = \mathbb{N}^d$ and $P(x) = \mathit{True}$ and $\sm = \mathit{id}$ this definition coincides with \Cref{definition:asymptotic_bound}.

\subsection{Timed Algorithms}
\label{section:timed_algorithms}

We borrow various definitions and terminology from other works that deal with formalizing time complexity~\cite{lightweight_semiformal_time_complexity_analysis_for_purely_functional_data_structures,a_coq_library_for_internal_verification_of_running_times,automatic_complexity_analysis,a_machine_checked_proof_of_the_average_case_complexity_of_quicksort_in_coq}.
We summarize these here with some small modifications.
We use natural numbers to count time steps.
What constitutes $1$ ``time unit'' can be chosen depending on the context, and is specified in a running time model, see \Cref{section:running_time_model}.
We assume an eager evaluation strategy, which means that if we evaluate an expression, we first fully evaluate its subexpressions, which is how imperative programs are generally executed.
To make sure that every expression is only evaluated once, we use let expressions.

To ``profile'' running time for this evaluation strategy, we use a \defname{time monad}~\cite{a_machine_checked_proof_of_the_average_case_complexity_of_quicksort_in_coq}.
A monad is a type transformer with associated operations that satisfies certain laws.
In our case, the type transformer is $\timed$, defined by $\timed(t) := t \times \mathbb{N}$, which adds the ``cost'' to an output of type $t$.

For those familiar with monadic programming this may all be standard.
We discuss some more details here and fix some notation.
\begin{definition}
\label[definition]{definition:time_monad}
    We define the following monadic operations and auxiliary functions.
    The curly braces $\{~\}$ indicate that a type argument is \emph{implicit} in Rocq.
    \begin{equation*}
    \begin{array}{ll}
        \timed(t) &:= t \times \mathbb{N} \\
        \return \{t\} (x : t) : \timed(t) &:= (x, 0) \\
        \projvalue \{t\} ((x : t, n : \mathbb{N}) : \timed(t)) : t &:= x \\
        \projtime \{t\} ((x : t, n : \mathbb{N}) : \timed(t)) : \mathbb{N} &:= n \\
        \multicolumn{2}{l}{\bind \{t_1, t_2\} (\tx : \timed(t_1), \tf : t_1 \rightarrow \timed(t_2)) : \timed(t_2)} \\
        \multicolumn{2}{l}{\hspace{1.5cm}:= \mathbf{let}~(x, n) := \tf (\projvalue(\tx))~\mathbf{in}~(x, \projtime(\tx) + n)} \\
        \mathit{work}(n : \mathbb{N}) : \timed(\mathit{unit}) &:= (\mathit{tt}, n) \\
        \multicolumn{2}{l}{\hspace{3cm}\text{where $\mathit{tt}$ is the only instance of $\mathit{unit}$}}
    \end{array}
    \end{equation*}
    The \defname{time monad} is then the structure $(\timed, \return, \bind)$.
    The proofs that this satisfies the monad laws are trivial and omitted for brevity.
\end{definition}

An untimed algorithm is a Rocq function $f : t \rightarrow u$ and a \defname{timed algorithm} is a function $\tf : t \rightarrow \timed(u)$ that returns both the result of the algorithm and the time it takes to compute it.
This time monad enables us to take an untimed algorithm, insert time annotations into it to say how many time units each computation step takes, and then obtain a \defname{timed algorithm}.
So, the monad uses the step-counting as a side effect.
The function $\return$ turns a term of type $t$ into a term of type $\timed(t)$ by attaching zero time cost to it.
The function $\mathit{work}$ just adds a specified number of time costs.
Projecting the result of $\tf$ to $t$ gives back the result of $f$,
while $\tc := \projtime \circ \tf$ is the function that returns only the time, which we call its \defname{step-counting function}~\cite{automatic_complexity_analysis}.
Proving the time complexity of an algorithm thus means proving the asymptotic complexity of its step-counting function.

A crucial part of the monad is the function $\bind$ which enables the composition of timed algorithms without explicitly having to specify the time-cost arithmetic.
If $\tf : t_1 \rightarrow \timed(t_2)$ and $\tf' : t_2 \rightarrow \timed(t_3)$, we would like to have the ``timed composition'' of $\tf'$ and $\tf$, something like $\tf' \circ \tf : t_1 \rightarrow \timed(t_3)$, but this normal function composition is not well-typed.
The $\bind$ operation enables such a composition, because the composition of the timed algorithms $\tf$ and $\tf'$ is just $\lambda x : t_1 \boundin \bind(\tf(x), \tf')$.

We also introduce some standard monadic notations to simplify writing a timed algorithm, along with $\pluseq{}$ notation for adding time units, borrowed from McCarthy et al.~\cite{a_coq_library_for_internal_verification_of_running_times}.
\begin{definition}
\label[definition]{definition:time_monad_notation}
    We introduce the following notation for timed algorithms:
    \begin{itemize}
        \item $\text{``$\wrap x$''} := \return(x)$, \\
        to turn a term of type $t$ into a term of type $\timed(t)$.

        \item $\text{``$x \leftarrow \tx_1; \tx_2$''} := \bind(\tx_1, (\lambda x \boundin \tx_2))$, \\
        as a timed version of $\mathbf{let}~x := \tx_1~\mathbf{in}~\tx_2$, but since $\tx_1 : \timed(t_1)$ and $x : t_1$, this $\mathbf{let}$ is not well-typed; the idea of $\text{``$x \leftarrow \tx_1; \tx_2$''}$ is to first compute $\tx_1$, keeping track of the time, then substitute this for $x$ in $\tx_2$, while passing along the time cost.

        \item $\text{``$\pluseq{n} \tx$''} := \bind(\mathit{work}(n), (\lambda \_ \boundin \tx))$, \\
        to add $n$ time-units and continue computing $\tx$.
    \end{itemize}
\end{definition}

\begin{example}\label[example]{example:get_outgoing_blocks_rec}
We use $\mathit{get\_outgoing\_blocks\_rec}$, a recursively defined subroutine of the Kanellakis-Smolka algorithm (\Cref{section:formalization_of_kanellakis_smolka_algorithm}), as a running example.
Given a node $s$ and a list $\mathit{adj}$ of the successors of $s$ under a fixed action, it collects the blocks of the partition $p$ that contain those successors: for each $w \in \mathit{adj}$ it looks up the containing block with $\mathit{find\_block}$ and adds it to an accumulating set with $\mathit{insert\_set}$.
Each step adds a few time units with $\pluseq{}$, the recursive result is bound with $\leftarrow$, and results are returned with $\wrap{}$.
This function, like every timed function shown in this paper, is part of the accompanying Rocq development~\cite{rocq_code_time_complexity_2026}; we prove its time complexity in \Cref{section:substitution_method}.
\begin{MintedVerbatim}[commandchars=\\\{\}]
\PYG{k+kn}{Fixpoint} \PYG{n}{get\PYGZus{}outgoing\PYGZus{}blocks\PYGZus{}rec} \PYG{o}{(}\PYG{n}{s} \PYG{o}{:} \PYG{n}{node}\PYG{o}{)}
    \PYG{o}{(}\PYG{n}{adj} \PYG{o}{:} \PYG{n}{list} \PYG{n}{node}\PYG{o}{)} \PYG{o}{:} \PYG{n}{timed} \PYG{o}{(}\PYG{n}{gset} \PYG{n}{block\PYGZus{}index}\PYG{o}{)} \PYG{o}{:=}
    \PYG{o}{+=} \PYG{l+m+mi}{2}\PYG{o}{;}
    \PYG{k}{match} \PYG{n}{adj} \PYG{k}{with}
    \PYG{o}{|} \PYG{n}{nil} \PYG{o}{=\PYGZgt{}}
        \PYG{o}{+=} \PYG{l+m+mi}{1}\PYG{o}{;} \PYG{o}{\PYGZlt{}==} \PYG{n}{empty}
    \PYG{o}{|} \PYG{n}{cons} \PYG{n}{w} \PYG{n}{ws} \PYG{o}{=\PYGZgt{}}
        \PYG{o}{+=} \PYG{l+m+mi}{3}\PYG{o}{;} \PYG{n}{b\PYGZus{}option} \PYG{o}{\PYGZlt{}\PYGZhy{}} \PYG{n}{find\PYGZus{}block} \PYG{n}{p} \PYG{n}{w}\PYG{o}{;}
        \PYG{o}{+=} \PYG{l+m+mi}{2}\PYG{o}{;}
        \PYG{k}{match} \PYG{n}{b\PYGZus{}option} \PYG{k}{with}
        \PYG{o}{|} \PYG{n}{Some} \PYG{n}{b} \PYG{o}{=\PYGZgt{}}
            \PYG{o}{+=} \PYG{l+m+mi}{3}\PYG{o}{;} \PYG{n}{rec} \PYG{o}{\PYGZlt{}\PYGZhy{}} \PYG{n}{get\PYGZus{}outgoing\PYGZus{}blocks\PYGZus{}rec} \PYG{n}{s} \PYG{n}{ws}\PYG{o}{;}
            \PYG{o}{+=} \PYG{l+m+mi}{3}\PYG{o}{;} \PYG{n}{result} \PYG{o}{\PYGZlt{}\PYGZhy{}} \PYG{n}{insert\PYGZus{}set} \PYG{n}{rec} \PYG{n}{b}\PYG{o}{;}
            \PYG{o}{+=} \PYG{l+m+mi}{1}\PYG{o}{;} \PYG{o}{\PYGZlt{}==} \PYG{n}{result}
        \PYG{o}{|} \PYG{n}{None} \PYG{o}{=\PYGZgt{}}
        \PYG{c}{(* does not occur: successors lie in a block *)}
            \PYG{o}{+=} \PYG{l+m+mi}{1}\PYG{o}{;} \PYG{o}{\PYGZlt{}==} \PYG{n}{empty}
        \PYG{k}{end}
    \PYG{k}{end}\PYG{o}{.}
\end{MintedVerbatim}
\end{example}

\section{Proof Methods for Complexity Analysis}
\label{section:methods_for_complexity_analysis}

We use two complementary approaches to prove complexity lemmas: the \emph{substitution method} and the \emph{rule-based method}.
The rule-based method works on the non-recursive structure of an algorithm: it decomposes a complexity goal along the monadic and control-flow constructs and discharges the resulting subgoals from the complexity lemmas of the subprocedures, without unfolding them or naming a constant.
It cannot cross a recursive call, however, so recursive functions are handled with the substitution method, where we guess a concrete cost expression and verify it by induction.
Typically the two combine: each recursive subroutine gets one substitution-method lemma, and the rule-based method composes these into the whole algorithm's complexity.

\subsection{Substitution Method}
\label{section:substitution_method}

As an example, we consider a complexity proof for the subroutine $\mathit{get\_outgoing\_blocks\_rec}$ introduced in \Cref{section:timed_algorithms}.
Recall that it recurses over list $\mathit{adj}$, calling subprocedures $\mathit{find\_block}$ and $\mathit{insert\_set}$ once per element.
Both are constant-time operations under our running time model (\Cref{section:running_time_model}).
A goal like $\projtime \circ \mathit{get\_outgoing\_blocks\_rec} = \GenBigO(v, \mathit{adj} \mid P \boundinbigo \cf(\sm(v, \mathit{adj})))$ asks us to prove that there exists a $c$ such that $\projtime(\mathit{get\_outgoing\_blocks\_rec}(v, \mathit{adj})) \leq c \cdot \cf(\sm(v, \mathit{adj}))$ for all inputs satisfying $P$.
Here there is no precondition and the routine is linear in the length of $\mathit{adj}$, so $\sm(v, \mathit{adj}) = |\mathit{adj}|$ and $\cf(n) = n + 1$.
An approach that always works is to pick a value for $c$ and prove it is sufficient.
Since $\mathit{get\_outgoing\_blocks\_rec}$ is recursive, this proof proceeds by induction on $\mathit{adj}$: fixing $c$ up front is what makes the induction go through, as the induction hypothesis then bounds the recursive call.
This is known in the literature as the {\em substitution method}~\cite{introduction_to_algorithms_3rd_edition}, because we substitute our guessed solution during induction.
Such proofs are mostly standard Rocq, but we discuss some techniques we use to simplify them.

\paragraph{Picking a Constant.}
Timed algorithms typically call subprocedures; e.g., $\mathit{get\_outgoing\_blocks\_rec}$ calls $\mathit{find\_block}$ and $\mathit{insert\_set}$.
The complexity proof needs to compose their complexities.
To keep proofs local and on the level of big-O as much as possible, we should avoid unfolding those procedures.
Instead we prefer to prove in separate lemmas that $\projtime \circ \mathit{find\_block} = \GenBigO(1)$ and $\projtime \circ \mathit{insert\_set} = \GenBigO(1)$, giving constants $c_1$ and $c_2$ with $\projtime(\mathit{find\_block}(\dots)) \leq c_1$ and $\projtime(\mathit{insert\_set}(\dots)) \leq c_2$, inequalities we can later substitute.
We then combine $c_1$ and $c_2$ with the constant work in the body to construct our constant $c$ for $\mathit{get\_outgoing\_blocks\_rec}$; in the mechanization this is $c = c_1 + c_2 + 20$. %JK: confirmed get_outgoing_blocks_rec_linear_in_length, exists ... statement

\paragraph{Rewriting Time Expressions.}
To simplify rewriting running time expressions, we can apply the following rewrite rules exhaustively by adding them to a hint database and using the \texttt{autorewrite} tactic.
\begin{align*}
    \projtime(\wrap x) & = 0 \\
    \projtime (x \leftarrow m ; \tf(x)) & = \projtime(m) + \projtime(\tf(\projvalue(m))) \\
    \projtime (\pluseq{n} m) & = n + \projtime(m)
\end{align*}

Additionally, we program a \texttt{normalize\_math} tactic that applies distributivity and associativity to arithmetic expressions and merges constant terms.
Take, e.g., the expression $\projtime(\mathit{get\_outgoing\_blocks\_rec}(v, \mathit{cons}(w, \mathit{ws})))$, counting the running time of one recursive step.
After the match on the result of $\mathit{find\_block}(p, w)$ our tactics rewrite the reachable case into $14 + \projtime(\mathit{find\_block}(p, w)) +$\\
$\projtime(\mathit{get\_outgoing\_blocks\_rec}(v, \mathit{ws})) + \projtime(\mathit{insert\_set}(\mathit{rec}, b))$.

\paragraph{Performing Substitutions.}
Pen-and-paper proofs with the substitution method often use chains of inequalities like $\mathit{expr}_1 \leq \mathit{expr}_2 \leq \dots \leq \mathit{expr}_k$.
In Rocq, there is no built-in syntax for this, but we can still substitute inequalities using \emph{setoid rewriting}.
If we have a goal of the form $g(x) \leq b$, where $g(x)$ is an expression that only uses addition and multiplication, and we have a hypothesis of the form $x \leq y$, then we can transform it to the sufficient goal $g(y) \leq b$ using the \texttt{setoid\_rewrite} tactic.
Note that this substitution is only valid because timed algorithms and complexity functions use $\mathbb{N}$ rather than $\mathbb{Z}$, so multiplication is monotonic.

The validity of such a substitution must be declared explicitly by providing instances of the \texttt{Proper} typeclass.
Usually this class is used for equivalence relations, but there is no reason it cannot be used for a partial order like \texttt{le} ($\leq$).
Instances of this class declare a monotonicity property, e.g., $n_1 \leq n_1'$ and $n_2 \leq n_2'$ imply $n_1 + n_2 \leq n_1' + n_2'$.
\begin{MintedVerbatim}[commandchars=\\\{\}]
\PYG{k+kn}{Instance} \PYG{n}{add\PYGZus{}respects\PYGZus{}le} \PYG{o}{:} \PYG{n}{Proper} \PYG{o}{(}\PYG{n}{le} \PYG{o}{==\PYGZgt{}} \PYG{n}{le} \PYG{o}{==\PYGZgt{}} \PYG{n}{le}\PYG{o}{)} \PYG{n}{add}\PYG{o}{.}
\PYG{k+kn}{Instance} \PYG{n}{mul\PYGZus{}respects\PYGZus{}le} \PYG{o}{:} \PYG{n}{Proper} \PYG{o}{(}\PYG{n}{le} \PYG{o}{==\PYGZgt{}} \PYG{n}{le} \PYG{o}{==\PYGZgt{}} \PYG{n}{le}\PYG{o}{)} \PYG{n}{mul}\PYG{o}{.}
\end{MintedVerbatim}

\subsection{Rule-Based Methods}
\label{section:rule_based_methods}

The substitution method is effective but heavyweight: we must commit to a constant at the start of the proof and carry explicit cost arithmetic throughout. Where possible we would rather stay at the level of asymptotic complexity and ignore constant factors and terms altogether. This cannot be done for a whole proof: recursion in particular forces us to name the constants, as argued convincingly in~\cite{a_fistful_of_dollars_formalizing_asymptotic_complexity_claims_via_deductive_program_verification}. In that work, based on separation logic with time credits, the cost is recorded in the precondition, and the reasoning rules, read from bottom to top, synthesize explicit cost formulas.

Our rules take a different trade-off: they stay entirely at the level of
big-O, but they apply only to the \emph{non-recursive} structure of an
algorithm and to the composition of complexity lemmas that have already
been established by either method. Whenever a rule cannot make progress---at a recursive call, or when a hypothesis it produces is still too strong---we ``open up'' the abstract definition and continue with the
substitution method.

Our reasoning steps are given as inference rules in \Cref{figure:complexity_inference_rules}. These rules reflect proven lemmas. The rules are of the form
{\small    \begin{mathpar}
        \inferrule*{
           \mbox{hypothesis}_1 \ldots \mbox{hypothesis}_2
        }{
            \tc \equalswide \GenBigO(x \mid P(x) \boundinbigo \cf(\sm(x)))
        }
    \end{mathpar}
}    where $\tc : t \rightarrow \mathbb{N}$ is a step-counting function,
 $\cf : \mathbb{N}^d \rightarrow \mathbb{N}$ is a complexity function, $\sm : t \rightarrow \mathbb{N}$ is a size measure and $P : t \rightarrow \Prop$ is a predicate. Often the step counting function $\tc$ will be of the form $\projtime \circ \tf$, where $\tf : t \rightarrow \timed(u)$ is the actual timed algorithm that we want to prove the complexity of. The rules are typically applied bottom-up: to prove a complexity goal, this statement is matched with the conclusion of the rule, $\tc \equalswide \GenBigO(x \mid P(x) \boundinbigo \cf(\sm(x)))$ and if successful, the hypotheses have to be proven as new goals.

A limitation of these rules is that we have to make separate variations for functions with types other than $t \rightarrow \mathit{timed}(u)$, such as curried types like $t_1 \rightarrow t_2 \rightarrow \mathit{timed}(u)$ and dependent types like $\Pi x : t \boundin \timed(u(x))$.

\paragraph{No rule for recursion.}
\Cref{figure:complexity_inference_rules} contains no rule for recursively defined functions, and this is deliberate.
To analyze a \texttt{Fixpoint} or a \texttt{fix} at the level of big-O we would have to assume the conclusion, i.e., some bound $\BigO(\cf(\sm(x)))$, for the recursive calls and re-derive it for the body, but the constant hidden by the $\BigO$ is not preserved across the call, so the induction does not go through; see~\cite[Fig.~2]{a_fistful_of_dollars_formalizing_asymptotic_complexity_claims_via_deductive_program_verification} for a worked counterexample.
We therefore treat every recursive function with the substitution method (\Cref{section:substitution_method}), guessing an explicit cost expression whose induction \emph{does} go through.

\begin{figure}[ht]
    \begin{mathpar}
        \scriptsize
        \inferrule*[left=RET]{
            ~
        }{
            \projtime \circ (\lambda x \boundin \wrap \uf(x)) \equalswide \GenBigO(x \mid P(x) \boundinbigo \cf(\sm(x)))
        }

        \inferrule*[left=WORK]{
            \projtime \circ \tf \equalswide \GenBigO(x \mid P(x) \boundinbigo \cf(\sm(x)))
        }{
            \projtime \circ (\lambda x \boundin \pluseq{n} \tf(x)) \equalswide \GenBigO(x \mid P(x) \boundinbigo \cf(\sm(x)))
        }

        \inferrule*[left=BIND]{
            \projtime \circ \tf_1 \equalswide \GenBigO(x \mid P(x) \boundinbigo \cf(\sm(x)) \\
            \projtime \circ (\lambda x \boundin \tf_2(x, \projvalue(\tf_1(x)))) \equalswide \GenBigO(x \mid P(x) \boundinbigo \cf(\sm(x))))
        }{
            \projtime \circ (\lambda x \boundin y \leftarrow \tf_1(x) ; \tf_2(x, y)) \equalswide \GenBigO(x \mid P(x) \boundinbigo \cf(\sm(x)))
        }

        \inferrule*[left=BOOL]{
            \tc_1 \equalswide \GenBigO(x \mid P(x) \land \uf(x) \boundinbigo \cf(\sm(x))) \\
            \tc_2 \equalswide \GenBigO(x \mid P(x) \land \lnot \uf(x) \boundinbigo \cf(\sm(x)))
        }{
            (\lambda x \boundin \mathbf{if} ~ \uf(x) ~ \mathbf{then} ~ \tc_1(x) ~ \mathbf{else} ~ \tc_2(x)) \equalswide \GenBigO(x \mid P(x) \boundinbigo \cf(\sm(x)))
        }

        \inferrule*[left=OPTION]{
            \tc_1 \equalswide \GenBigO(x, y \mid P(x) \land \uf(x) = \mathit{Some}(y) \boundinbigo \cf(\sm(x))) \\
            \tc_2 \equalswide \GenBigO(x \mid P(x) \land \uf(x) = \mathit{None} \boundinbigo \cf(\sm(x)))
        }{
            (\lambda x \boundin \mathbf{match} ~ \uf(x) ~ \mathbf{with} ~ \mathit{Some}(y) \Rightarrow \tc_1(x, y) ~|~\mathit{None} \Rightarrow \tc_2(x) ~ \mathbf{end}) \\
            = \GenBigO(x \mid P(x) \boundinbigo \cf(\sm(x)))
        }

        \inferrule*[left=COMPAT]{
            \tc \equalswide \GenBigO(x \mid P(x) \boundinbigo \cf(\sm(x))) \\
            \cf \equalswide \GenBigO(\cf')
        }{
            \tc \equalswide \GenBigO(x \mid P(x) \boundinbigo \cf'(\sm(x)))
        }

        \inferrule*[left=GEN-CONST]{
            \projtime \circ \tf \equalswide \GenBigO(x \boundinbigo 1)
        }{
            \projtime \circ \tf \circ \uf \equalswide \GenBigO(x \mid P(x) \boundinbigo \cf(\sm(x)))
        }

        \inferrule*[left=GEN-LINEAR]{
            \projtime \circ \tf \equalswide \GenBigO(x \boundinbigo \sm(x) + 1) \\
            \sm \circ \uf \equalswide \GenBigO(y \mid P(y) \boundinbigo \cf(\sm'(y)))
        }{
            \projtime \circ \tf \circ \uf \equalswide \GenBigO(y \mid P(y) \boundinbigo \cf(\sm'(y)))
        }
    \end{mathpar}
    \caption{Complexity inference rules; free variables of the form $\uf : t \rightarrow u$ are functions, $\tf : t \rightarrow \timed(u)$ are timed algorithms, $\tc : t \rightarrow \mathbb{N}$ are step-counting functions, $\cf : \mathbb{N}^d \rightarrow \mathbb{N}$ are complexity functions, $\sm : t \rightarrow \mathbb{N}$ are size measures, $P : t \rightarrow \Prop$ are predicates; $x, y : t$ are bound variables}
    \label{figure:complexity_inference_rules}
\end{figure}

\paragraph{Monadic Notation Rules.}
First we give rules for the monadic expressions from \Cref{definition:time_monad_notation}.
The \textsc{RET} rule states that $\return$ expressions automatically have any complexity, which is obvious as $\projtime(\wrap x) = 0$.
The \textsc{WORK} rule states that adding a constant number of time units does not increase the complexity ($\BigO(1) + \BigO(\cf) = \BigO(\cf)$).
The \textsc{BIND} rule is for multi-step algorithms and states that if two statements have the same complexity, then their sequential composition also has that complexity ($\BigO(\cf) + \BigO(\cf) = \BigO(\cf)$).

\paragraph{Control Flow Rules.}
Next we have rules for $\mathbf{if}$ and $\mathbf{match}$ expressions.
The \textsc{BOOL} and \textsc{OPTION} rules state that if all branches have complexity $\BigO(\cf)$, then the whole expression has complexity $\BigO(\cf)$.

Since Rocq lemmas or tactics cannot access meta-informa\-tion of a type, we cannot implement a $\mathbf{match}$ rule that works for any possible type of matchee.
So, we must write a different rule for each inductive type.
As examples, we write rules for $\mathbb{B}$ and $\mathit{option}$; the formalization also covers $\mathbb{N}$ and $\mathit{list}$.

\paragraph{Complexity Rules.}
Finally we have rules that do not apply to the structure of the timed algorithm but reason about complexity in general.
These ``complexity rules'' are crucial to apply after the ``monadic notation'' and ``control flow'' rules that create new hypotheses that can often be proven automatically using  already-proven complexity lemmas. But these lemmas are often too strong so they have to be weakened to be applicable in a specific context. The ``complexity rules'' provide that.

The compatibility rule \textsc{COMPAT} states that if step-counting function $\tc$ has complexity $\BigO(\cf)$, and $\cf = \BigO(\cf')$, then $\tc$ has complexity $\BigO(\cf')$.
This rule is often useful after application of the \textsc{BIND} rule.
For example, consider the situation where we have lemmas stating that $\tf_1$ takes $\BigO(n \cdot \log(n))$ time, and $\tf_2$ takes $\BigO(n)$ time. If we attempt to prove that $\lambda x \boundin y \leftarrow \tf_1(x) ; \tf_2(x, y)$ has $\BigO(n \cdot \log(n))$ complexity, applying \textsc{BIND} requires us to prove that both $\tf_1$ and $\tf_2$  are $\BigO(n \cdot \log(n))$.
Using \textsc{COMPAT}, we can use the lemma about $\tf_2$ to derive that $\tf_2$ is $\BigO(n\cdot\log(n))$.

The generalize-constant rule \textsc{GEN-CONST} states that an $\BigO(1)$ operation $\tf$ is constant time no matter what arguments we give (i.e., we can compose it with any function $\uf$), so it is complexity $\BigO(\cf)$ for any complexity function $\cf$.
Suppose we have a multi-step algorithm of complexity $\BigO(n)$ that calls a number of constant-time subprocedures.
Applying \textsc{BIND} to the algorithm yields a number of subgoals to prove that these constant-time subprocedures are $\BigO(n)$.
Using \textsc{GEN-CONST}, these subgoals are solved directly.
The generalize-linear rule \textsc{GEN-LINEAR} has a similar purpose, but works for linear-time rather than constant-time algorithms.

We implement the complexity reasoning in Rocq using the \texttt{complexity\_auto} tactic, which uses (1) Ltac \texttt{match!} constructs to select the appropriate rule, (2) try to apply the rules of Figure~\ref{figure:complexity_inference_rules} using backtracking, and (3) perform a typeclass search to find existing complexity lemmas.

\begin{example}\label[example]{example:get_outgoing_blocks}
As an example that combines the rules, take $\mathit{get\_outgoing\_blocks}$, the non-recursive wrapper around the helper $\mathit{get\_outgoing\_blocks\_rec}$ of \Cref{section:substitution_method}.
It fetches the adjacency set of $s$ under a label with $\mathit{get\_adj\_with\_label}$ (constant time), converts it to a list with $\mathit{iterate\_set}$, and folds the helper over that list.
\begin{MintedVerbatim}[commandchars=\\\{\}]
\PYG{k+kn}{Definition} \PYG{n}{get\PYGZus{}outgoing\PYGZus{}blocks} \PYG{o}{(}\PYG{n}{s} \PYG{o}{:} \PYG{n}{node}\PYG{o}{)}
    \PYG{o}{(}\PYG{n}{a} \PYG{o}{:} \PYG{n}{edge\PYGZus{}label}\PYG{o}{)} \PYG{o}{:} \PYG{n}{timed} \PYG{o}{(}\PYG{n}{gset} \PYG{n}{block\PYGZus{}index}\PYG{o}{)} \PYG{o}{:=}
    \PYG{o}{+=} \PYG{l+m+mi}{4}\PYG{o}{;} \PYG{n}{adj} \PYG{o}{\PYGZlt{}\PYGZhy{}} \PYG{n}{get\PYGZus{}adj\PYGZus{}with\PYGZus{}label} \PYG{n}{mks} \PYG{n}{s} \PYG{n}{a}\PYG{o}{;}
    \PYG{o}{+=} \PYG{l+m+mi}{2}\PYG{o}{;} \PYG{n}{elements} \PYG{o}{\PYGZlt{}\PYGZhy{}} \PYG{n}{iterate\PYGZus{}set} \PYG{n}{adj}\PYG{o}{;}
    \PYG{o}{+=} \PYG{l+m+mi}{3}\PYG{o}{;} \PYG{n}{result} \PYG{o}{\PYGZlt{}\PYGZhy{}} \PYG{n}{get\PYGZus{}outgoing\PYGZus{}blocks\PYGZus{}rec} \PYG{n}{s} \PYG{n}{elements}\PYG{o}{;}
    \PYG{o}{+=} \PYG{l+m+mi}{1}\PYG{o}{;} \PYG{o}{\PYGZlt{}==} \PYG{n}{result}\PYG{o}{.}
\end{MintedVerbatim}
Its complexity goal is
\[
    \textindisplaystyle \projtime \circ \mathit{get\_outgoing\_blocks} = \GenBigO(s, \mathit{\labela} \boundinbigo \outgoingdegree(s, \mathit{\labela}) + 1),
\]
the mechanized form of the first step in the proof of \Cref{lemma:find_splitter_complexity}.
The \texttt{complexity\_auto} tactic matches the $\pluseq{}$ and $\leftarrow$ constructs and applies \textsc{WORK}, \textsc{BIND} and \textsc{RET}, closing the constant-time adjacency immediately with \textsc{GEN-CONST} and the corresponding $\BigO(1)$ lemma, leaving two subgoals: that both $\mathit{iterate\_set}$ and $\mathit{get\_outgoing\_blocks\_rec}$ are $\BigO(\outgoingdegree(s, \mathit{\labela}) + 1)$.
For $\mathit{iterate\_set}$ a library lemma gives linearity in the \emph{cardinality} of its argument; \textsc{GEN-LINEAR} turns this into the subgoal because the cardinality of the adjacency set of $s$ is exactly $\outgoingdegree(s, \mathit{\labela})$.
We proved $\mathit{get\_outgoing\_blocks\_rec}$ is linear in the length of its list argument (\Cref{section:substitution_method}); that length is the cardinality of the adjacency set, i.e., $\outgoingdegree(s, \mathit{\labela})$, so \textsc{COMPAT} weakens the lemma to close the subgoal.
\end{example}

\section{Running time model}
\label{section:running_time_model}
We first describe the assumed running time model for the algorithm and its data structures.
\begin{definition}[Running Time Model]
\label[definition]{definition:running_time_model}
    A \defname{running time model} is a description of the following:
    \begin{enumerate}
        \item the basic operations that may be used to write a timed algorithm,
        \item how many time units it takes to evaluate each basic operation, and
        \item the evaluation strategy used when executing the program.
    \end{enumerate}
\end{definition}

The definition of our time monad assumes an eager, call-by-value evaluation strategy for~(3), which models a realistic implementation of the Kanellakis-Smolka algorithm.
The time monad and our methods for proving time complexity are agnostic toward~(1) and~(2), so we must define these explicitly when implementing a timed algorithm in Rocq.

Different running time models can be defined.
For example, the timed functions shown so far charge a fixed number of time units to each basic operation via $\pluseq{}$.
Running time models can also count other quantities, like the number of comparisons in a sorting algorithm~\cite{a_machine_checked_proof_of_the_average_case_complexity_of_quicksort_in_coq}, memory, or I/O operations.

For the Kanellakis-Smolka algorithm we use an extension of the running time model defined by Rosendahl and others~\cite{a_fistful_of_dollars_formalizing_asymptotic_complexity_claims_via_deductive_program_verification,a_coq_library_for_internal_verification_of_running_times,automatic_complexity_analysis}, which is quite standard for eagerly executed algorithms.
The running time model makes the following assumptions.
\begin{assumption}
    The following Gallina expressions each take 1 unit of time to evaluate:
    \begin{itemize}
        \item a local variable/parameter access
        \item a constructor or function call
        \item a built-in language construct like $\mathbf{match}$, $\mathbf{if}$ or $\mathbf{fun}$ %(lambda expression)
        \item a closed term, i.e., one that does not depend on local variables/parameters or state
        \item a projection call (such as $\mathit{fst}$ or a \texttt{Record} projection function)
    \end{itemize}
    Expressions of types in $\Prop$, i.e., proof terms, always have cost 0.
    These terms exist only at compile time for correctness purposes.
\end{assumption}

The algorithm also uses finite sets and maps.
For these we use the \texttt{stdpp} library~\cite{efficient_extensional_and_generic_finite_maps_in_coq_stdpp}.
Since the operations in this library are not timed, and to avoid extending the library with timing information, we treat these as basic operations in our running time model.
Concretely, \texttt{stdpp} implements finite sets and maps with balanced binary trees, so its operations are in reality logarithmic; we do not model that cost.
Instead we use \texttt{stdpp} only as an executable \emph{specification} of the operations' results, and charge the costs of the hash-table-based implementation that the pseudo-code intends.

Observe that any operation involving a key takes time proportional to the size needed to store the key.
This is formalized as {\em bytewidth\/} as follows.
\begin{definition}[Bytewidth]
    For $x : k$, let $\bytewidth(x)$ denote the amount of space needed to store it, defined as follows:
    \begin{itemize}
        \item if $k = \mathbb{N}$, then $\bytewidth(x) := 1$;
        \item if $k = \mathit{set}(k')$ or $k = \mathit{list}(k')$, then $\bytewidth(x) := 1 + \sum_{x' \in x} \bytewidth(x)$;
        \item if $k = k' \times k''$, then $\bytewidth((x_1, x_2)) := \bytewidth(x_1) + \bytewidth(x_2)$.
    \end{itemize}
\end{definition}
We use this to precisely specify the assumptions on running times for set and map operations in line with standard hash-table based implementations of these data structures~\cite{introduction_to_algorithms_3rd_edition}.
In particular, we assume that a set lookup, insertion and deletion take time proportional to the size needed to store the key, since hash tables can be implemented so they need 1 hash calculation and on average $\BigO(1)$ comparisons.
\begin{assumption}
    We assume the following costs for set/map operations.
    \begin{itemize}
        \item Lookup/insertion/deletion of key $x$ takes $\bytewidth(x)$ units.
        \item Choosing an arbitrary set element takes $1$ unit, assuming an implementation that maintains a handle to some element, as a linked hash map does.
        \item Union, difference, or equivalence testing of sets $s_1$ and $s_2$ takes $\bytewidth(s_2)$ units.
        \item Size calculation takes $1$ unit.
        \item Iteration (conversion from set/map to list) of $s$ takes $|s|$ units.
        Note we do not need $\bytewidth(s)$, as iteration does not inspect any of the elements, nor performs any hash calculations.
    \end{itemize}
\end{assumption}

We implement arrays as maps with domain $\mathbb{N}$ and prove that accesses take $\BigO(1)$ time.

\section{Strong Bisimulation and Partitions}
\label{section:bisimulation_and_partitions}
We now introduce strong bisimilarity on MKSs and partitions, which the Kanellakis-Smolka algorithm described next computes.

\subsection{Strong Bisimilarity}
\label{section:strong_bisimilarity}
We define strong bisimilarity on MKSs as a (straightforward) generalization of strong bisimilarity for KSs~\cite{characterizing_finite_kripke_structures_in_propositional_temporal_logic} and LTSs~\cite{a_calculus_of_communicating_systems}.
It is a relation on states such that related states can precisely mimic each other's behavior.

\begin{definition}[Strong Bisimilarity]
\label[definition]{definition:strong_bisimilarity}
    Let $G = (\States, \AP, \Actions,$ $\transitionfunction, \Labeling)$ be an MKS.
    Relation $R \subseteq \States \times \States$ is a \defname{strong bisimulation relation} if for all states $(s, s') \in R$ the following hold.
    \begin{itemize}
        \item $\Labeling(s) = \Labeling(s')$.
        \item For all $t \in \States$ and $a \in \Actions$, if $s \transition{a} t$, there exists a $t' \in \States$ such that $s' \transition{a} t'$ and $(t, t') \in R$.
        \item For all $t' \in \States$ and $a \in \Actions$, if $s' \transition{a} t'$, there exists a $t \in \States$ such that $s \transition{a} t$ and $(t, t') \in R$.
    \end{itemize}
    States $s, s' \in \States$ are \defname{strongly bisimilar}, written $s \stronglybisimilar_G s'$, if there exists a strong bisimulation relation $R$ such that $(s, s') \in R$. We write $s \stronglybisimilar s'$ if $G$ is clear from context.
\end{definition}

\begin{lemma}\cite{a_calculus_of_communicating_systems}
\label[lemma]{lemma:strong_bisimilarity_basic_properties}
    Strong bisimilarity is an equivalence relation and a strong bisimulation.
\end{lemma}

\subsection{Partitions} %Section 6.1
\label{section:partition_data_structures}

In this paper we use the Kanellakis-Smolka algorithm to illustrate our approach to time-complexity proofs. We introduce it in \Cref{section:formalization_of_kanellakis_smolka_algorithm}.
The algorithm is a partition refinement algorithm, where a partition is viewed as representing an equivalence relation, with the elements of the partition representing the equivalence classes.
We here provide the definitions necessary to formalize the algorithm.

\begin{definition}[Partition]
    A \defname{partition} is a set of sets $\pi = \{ B_0, \dots, B_{n - 1} \}$ where for all $0 \leq i < j < n$ we have $B_i \neq \emptyset$ (non-emptiness), and $B_i \cap B_j = \emptyset$ (disjointness). The $B_i$ are called the \defname{blocks} of the partition.

    We define the \defname{partitioned set} $\partitionedset{\pi}$ to be the set of all the elements of $\pi$.
    When $\partitionedset{\pi}$ is finite, we say $\pi$ is a \defname{finite partition}.
    The \defname{block count} is $|\pi|$.
    The \defname{induced equivalence relation} $\inducedrelation{\pi}$ is defined as $x \inducedrelation{\pi} x'$ iff $x$ and $x'$ are in the same block.
\end{definition}

\begin{definition}[Refinement]
\label[definition]{definition:refinement}
    A partition $\pi_1$ \defname{refines} a partition $\pi_2$, written $\pi_1 \refines \pi_2$, if
       $\partitionedsetequiv{\pi_1}{\pi_2}$, and
       the induced relation of $\pi_1$ is included in the induced relation of $\pi_2$, i.e., for all $x, x' \in \partitionedset{\pi_1}$, if $x \inducedrelation{\pi_1} x'$ then $x \inducedrelation{\pi_2} x'$.

    Additionally, $\pi_1$ \defname{strictly refines} $\pi_2$, written $\pi_1 \refinesstrictly \pi_2$, if $\pi_1 \refines \pi_2$ and $\pi_1 \neq \pi_2$.
\end{definition}

We have the following well-known properties.

\begin{fact}
\label[fact]{fact:refinement_properties}
    Relation $\refines$ is a partial order, i.e., it is reflexive, antisymmetric, and transitive.

    Relation $\refinesstrictly$ is a strict partial order, i.e., it is irreflexive, strictly antisymmetric w.r.t. $=$, and transitive.
    Furthermore, it is well-founded when restricted to finite partitions.%, so for all finite partitions $\pi$, there is no infinite chain $\dots \refinesstrictly \pi_1 \refinesstrictly \pi_2 \refinesstrictly \pi$.
\end{fact}

An important operation in partition refinement algorithms is splitting blocks into two.
If we have a block $B_i$, we can split off a set $\emptyset \subset B \subset B_i$ and get a new partition $(\pi \setminus \{ B_i \}) \cup \{ B, B_i \setminus B \}$.
This new partition has the same partitioned set and strictly refines the old partition.
Since $\refinesstrictly$ is well-founded, blocks can only be split a finite number of times.

\section{The Kanellakis-Smolka Algorithm} %Section 7
\label{section:formalization_of_kanellakis_smolka_algorithm}

To demonstrate the application of our methods to a real-world example, we prove the time complexity of the Kanellakis-Smolka algorithm \cite{ccs_expressions_finite_state_processes_and_three_problems_of_equivalence} for Mixed Kripke Structures (MKSs), which
we implement as a timed algorithm in Gallina.
The algorithm computes bisimilar states of a given finite state space~\cite{characterizing_finite_kripke_structures_in_propositional_temporal_logic,a_calculus_of_communicating_systems,concurrency_and_automata_on_infinite_sequences}.
It relies on partition refinement, which means it starts with a coarse partition of the states and iteratively \emph{refines} it (splitting blocks) until it reaches the desired result.
In \Cref{section:preliminaries,section:partition_data_structures}, we have introduced the basics of MKSs and partitions. Using  these,  we  describe in this section an implementation of the algorithm and prove its functional correctness. In the next section, we analyze its complexity.

\label{section:implementation_and_correctness}
The full algorithm as written in Rocq can be found in~\cite{rocq_code_time_complexity_2026}.

The algorithm has a \emph{preprocess} phase (\Cref{algorithm:preprocess}) that yields an initial partition, and
then repeatedly finds a \emph{splitter}.
A splitter is a pair of blocks $(B, B')$ such that for some outgoing label $a$, there are states $s, s' \in B$ with $s \transition{a} B'$ but not $s' \transition{a} B'$.
States $s$ and $s'$ are not bisimilar.
If no splitter exists, the partition is stable, and the induced relation is a strong bisimulation relation.
We discuss \Cref{algorithm:find_splitter} ($\mathit{find\_splitter}$), which searches for a splitter, in detail in \Cref{section:kanellakis_smolka_time_complexity}.

The overall algorithm is described in \Cref{algorithm:kanellakis_smolka}.
Lines 2-3 are the partition refinement step, where the $\mathbf{while}$ construct can be implemented using well-founded recursion~\cite{well_founded_recursion_done_right}.
\begin{algorithm}[ht]
\label{algorithm:kanellakis_smolka}
    \caption{$\mathit{kanellakis\_smolka}(G)$}
    $\pi := \mathit{preprocess}(G)$ \;
    \While{$\mathit{find\_splitter}(G, \pi)$ is $\mathit{Some}((B, B'))$}{
        $\pi := (\pi \setminus \{ B \}) \cup \{ B', B \setminus B' \}$ \;
    }
    \Return $\pi$ \;
\end{algorithm}

Correctness of \Cref{algorithm:kanellakis_smolka} follows from the following invariant~\cite{the_algorithmics_of_bisimilarity,ccs_expressions_finite_state_processes_and_three_problems_of_equivalence}.
\begin{definition}[Invariant]
\label[definition]{definition:kanellakis_smolka_invariant}
    Let $\pi$ be a partition.
    We say that $\pi$ satisfies the \defname{Kanellakis-Smolka invariant} w.r.t. $G$, written $\Inv{G}{\pi}$, if it satisfies
    \begin{description}
        \item[(I1)] exactly all states are partitioned by $\pi$, i.e., $\partitionedset{\pi} = \States$,
        \item[(I2)] bisimilar states are in the same block in $\pi$, i.e., for all $s, s' \in \States$ if $s \stronglybisimilar s'$ then $s \inducedrelation{\pi} s'$,
        \item[(I3)] states in the same block of $\pi$ have the same atomic proposition sets, i.e., for all $s, s' \in \States$ if $s \inducedrelation{\pi} s'$ then $\Labeling_G(s) = \Labeling_G(s')$, and
        \item[(I4)] states in the same block of $\pi$ have the same set of outgoing labels, i.e., for all $s, s' \in \States$ if $s \inducedrelation{\pi} s'$ then $\outgoinglabels_G(s) = \outgoinglabels_G(s')$.
    \end{description}
\end{definition}

The algorithm terminates when the partition is \defname{stable}, defined as follows.
\begin{definition}[Stability]
\label[definition]{definition:stability}
    Set $U_1 \subseteq \States$ is \defname{stable} w.r.t. set $U_2 \subseteq \States$ if for all $a \in \Actions$, either:
    \begin{itemize}
        \item for all $s \in U_1$ we have $s \transition{a} U_2$, or
        \item for all $s \in U_1$ we have $s \not\transition{a} U_2$.
    \end{itemize}
    Partition $\pi$ is \defname{stable} if for all blocks $B_1, B_2 \in \pi$ we have that $B_1$ is stable w.r.t. $B_2$.
\end{definition}

\Cref{algorithm:kanellakis_smolka} terminates since the partition can be refined only finitely many times.
Correctness is proven (formally in Rocq) by establishing that the invariant holds initially (\Cref{lemma:preprocessing_step_invariant}), the invariant is maintained (\Cref{lemma:find_splitter_some}), and the partition is stable upon termination (\Cref{lemma:find_splitter_none}).

\begin{lemma}
\label[lemma]{lemma:preprocessing_step_invariant}
    We have $\Inv{G}{\mathit{preprocess}(G)}$.
\end{lemma}

\begin{lemma}
\label[lemma]{lemma:find_splitter_some}
    If $\Inv{G}{\pi}$ and $\mathit{find\_splitter}(G, \pi) = \mathit{Some}((B, B_2))$, then all states in $B \setminus B_2$ are non-bisimilar to all states in $B_2$, and thus splitting on them maintains the invariant.
\end{lemma}

\begin{lemma}
\label[lemma]{lemma:find_splitter_none}
    If $\Inv{G}{\pi}$ and $\mathit{find\_splitter}(G, \pi) = \mathit{None}$, then $\pi$ is stable.
\end{lemma}

Together, these lemmas imply correctness of the Kanellakis-Smolka algorithm.

\begin{theorem}
\label[theorem]{lemma:kanellakis_smolka_correctness}
    If partition $\pi$ is stable and $\Inv{G}{\pi}$, then for all $s, s' \in \States$, we have $s \inducedrelation{\pi} s'$ if and only if $s \stronglybisimilar s'$.
\end{theorem}

\section{Complexity of the Kanellakis-Smolka algorithm} %Section 8
\label{section:complexity_of_ks}

We have already fixed the running time model (\Cref{section:running_time_model}), capturing assumptions on basic operations and their time costs.
We represent states, atomic propositions, and actions by a contiguous set of natural numbers, starting at $0$, so, e.g., $\States = \{ 0, \dots, n - 1 \}$.
We implement MKSs in Rocq using an adjacency list,
more specifically, we store the states in an array, storing at index $s$ both the atomic propositions $\Labeling(s)$ and an $\Actions \rightarrow 2^{\States}$ dictionary representing the outgoing transitions from $s$ (see \Cref{figure:mks_all_example} for an example).
We have proven the following result in Rocq.

\begin{lemma}
\label[lemma]{lemma:mks_representation_operations}
For an MKS in adjacency-list representation, for $s \in States$ and $a \in \Actions$,
    $\Labeling(s)$ and $\neighborhood(s, a)$ can be computed in
    $\BigO(1)$ time, and $\outgoinglabels(s)$ can be computed in
    $\BigO(\outgoingdegree_G(s))$ time.
\end{lemma}

\begin{figure}[ht]
    \centering
    \scriptsize
    \begin{tikzpicture}[
        every node/.style={font=\normalsize},
        state/.style={circle, draw, inner sep=2pt},
        trans/.style={-{Latex[length=2mm]}},
        block/.style={dotted, thick},
        auto
    ]
        % --- Transition graph (top-left); scale=0.75 shortens the edges ---
        \begin{scope}[scale=0.75]
        \node[state] (s0) at (0,2)   {$s_0$};
        \node[state] (s1) at (2.1,2) {$s_1$};
        \node[state] (s2) at (4.2,2) {$s_2$};
        \node[state] (s3) at (2.1,0) {$s_3$};
        \node[state] (s4) at (4.2,0) {$s_4$};

        % atomic proposition labels
        \node at ($(s0)+(-0.65,0.65)$)  {$\{x\}$};
        \node at ($(s1)+(0.65,0.65)$)  {$\{x\}$};
        \node at ($(s2)+(0.65,0.65)$)  {$\{x\}$};
        \node at ($(s3)+(0,-0.9)$)   {$\{x,y\}$};
        \node at ($(s4)+(0.65,-0.65)$) {$\{x\}$};

        % transitions
        \draw[trans] (s1) -- node[above] {$b$} (s0);
        \draw[trans] (s2) -- node[pos=0.4,above] {$b$} (s1);
        \draw[trans] (s4) -- node[above] {$b$} (s3);
        \draw[trans] (s0) to[bend left=10]  node[pos=0.6,above right,inner sep=1pt] {$a$} (s3);
        \draw[trans] (s0) to[bend right=10] node[pos=0.6,below left,inner sep=1pt]  {$b$} (s3);
        \draw[trans] (s1) -- node[pos=0.35,above right] {$a$} (s4);
        \draw[trans] (s3) -- node[pos=0.25,above left] {$a$} (s2);

        % partition (dotted regions)
        \draw[block] ($(s0)!0.5!(s1)$) ellipse [x radius=1.75, y radius=0.85];
        \draw[block] (s3) circle [radius=0.72];
        \draw[block] ($(s2)!0.5!(s4)$) ellipse [x radius=0.85, y radius=1.75];
        \end{scope}

        % --- Adjacency List MKS (top-right) ---
        \node[anchor=north west] at (4.2,2.2) {\parbox{9cm}{%
            \scriptsize
            \textbf{Adjacency List MKS}\\[4pt]
            $\mathit{act\_count} = 2$\\[4pt]
            $\mathit{nodes} = [$\\
              $\qquad \begin{array}[t]{@{}l@{}}
                (\{x\}, \{a \mapsto \{s_3\}, b \mapsto \{s_3\}\}),\\
                (\{x\}, \{a \mapsto \{s_4\}, b \mapsto \{s_0\}\}),\\
                (\{x\}, \{b \mapsto \{s_1\}\}),\\
                (\{x,y\}, \{a \mapsto \{s_2\}\}),\\
                (\{x\}, \{b \mapsto \{s_3\}\})\hfill]
            \end{array}$
        }};

        % --- BiMap Partition (bottom-left) ---
        \node[anchor=north west] at (-0.7,-1.2) {\parbox{6.5cm}{%
            \scriptsize
            \textbf{BiMap Partition}\\[4pt]
            $\mathit{blocks} = [\{s_0,s_1\}, \{s_2,s_4\}, \{s_3\}]$\\[4pt]
            $\mathit{indices} = \{\begin{array}[t]{@{}l@{\quad}l@{}}
                s_0 \mapsto 0, & s_1 \mapsto 0,\\
                s_2 \mapsto 1, & s_3 \mapsto 2,\\
                s_4 \mapsto 1 & \}
            \end{array}$
        }};

        % --- Key Partition (bottom-right) ---
        \node[anchor=north west] at (4.2,-1.2) {\parbox{9cm}{%
            \scriptsize
            \textbf{Key Partition}\\[4pt]
            $\mathit{key}(s) = (\Labeling(s), \outgoinglabels(s))$\\[4pt]
            $\mathit{map} = \{$\\
            $\qquad \begin{array}[t]{@{}l@{\quad}l@{}}
                (\{x\}, \{a,b\})   & \mapsto \{s_0, s_1\},\\
                (\{x\}, \{b\})     & \mapsto \{s_2, s_4\},\\
                (\{x,y\}, \{a,b\}) & \mapsto \{s_3\}\hfill\}
            \end{array}$
        }};
    \end{tikzpicture}%
    \caption{MKS with 2 atomic propositions $x$ and $y$ and 2 actions $a$ and $b$, where the dotted lines represent a partition of the states; shown are the Adjacency List representation of the MKS, and the BiMap and Key Partition representations.}
    \label{figure:mks_all_example}
\end{figure}

In Rocq, we implement the finite partition using a \defname{Bidirectional Map Partition} (BiMap).
See \Cref{figure:mks_all_example} for an example.

\begin{definition}[Bidirectional Map Partition (BiMap)]
A Bidirectional Map Partition stores (1) an array of finite sets representing the blocks, and (2) a finite map that points from every element $x$ to the index of the block that contains $x$.
\end{definition}

\begin{lemma}
\label[lemma]{lemma:bimap_partition_operations}
    The components of BiMap Partition have the following running times.
    \begin{itemize}
        \item The $i$th block can be retrieved in $\BigO(1)$ time.

        \item For all elements $x$, the index of the block $B_i$ that
          contains $x$ can be calculated in $\BigO(1)$ time.

        \item A block $B_i$ can be split in $\BigO(n)$ time.
    \end{itemize}
\end{lemma}

\subsection{Structure of the complexity analysis} %Section 8.1
% Structure of the mechanized Kanellakis-Smolka time-complexity proof.
% Single-column variant: boxes carry name + reference + (for substitution
% lemmas) the explicit constant; the O(...) size measures are dropped here and
% shown in the body where each lemma is stated.
% Inlined (not standalone): boxes carry live \Cref{} and paper macros.
% Palette: OpenTikZ / Okabe-Ito (otblue, otorange, otteal, otgray).
\newcommand{\ksfnbf}[1]{{\ttfamily\bfseries #1}}
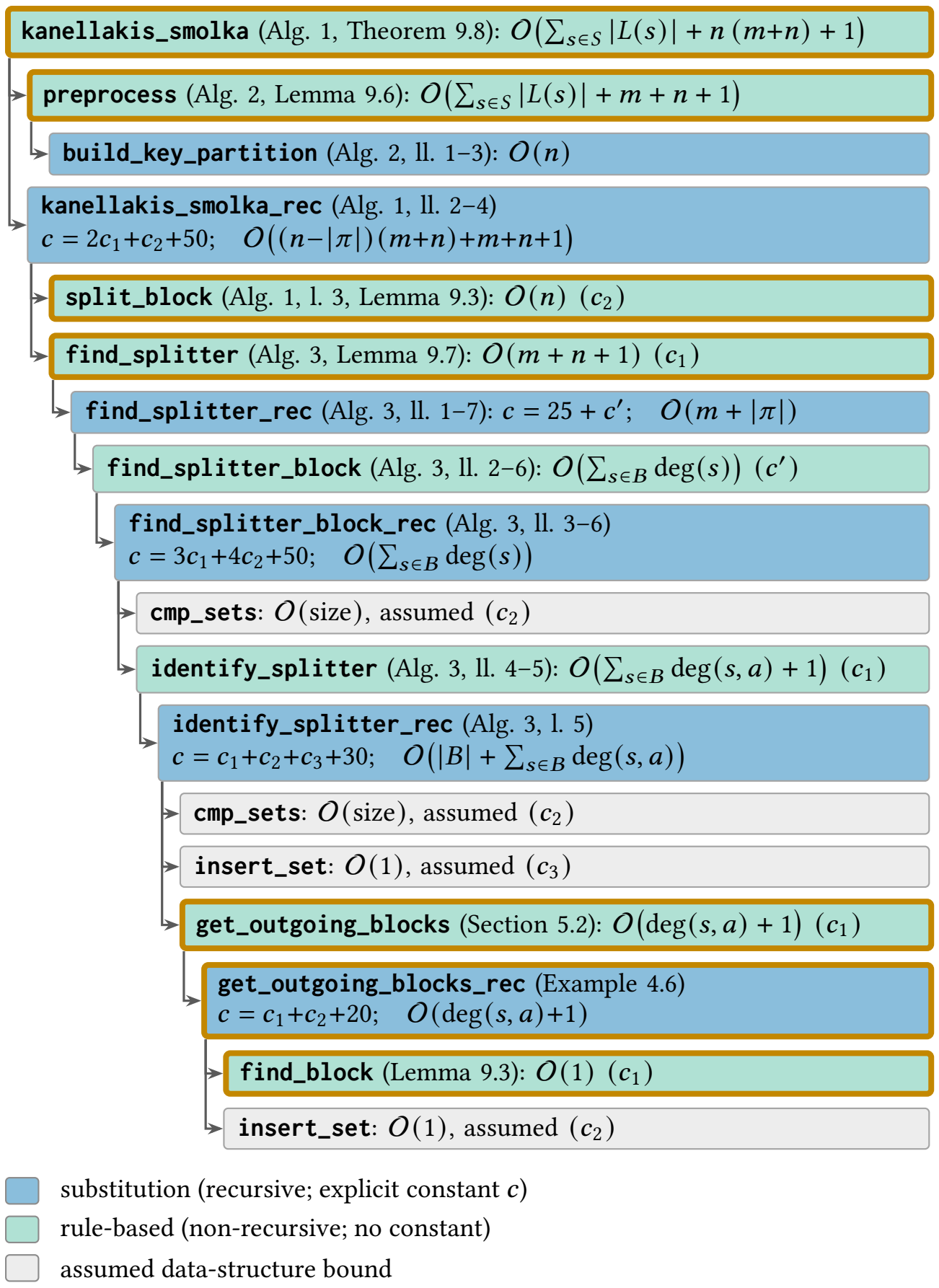
\begin{figure}[t]
  \centering
  \begin{tikzpicture}[
    font=\scriptsize,
    box/.style={
      draw=otgray!55, rounded corners=1.1pt, anchor=north west,
      line width=0.4pt, inner xsep=3.5pt, inner ysep=2pt,
      align=left,
    },
    % rt=<depth>: widen the box so its right edge lines up at the column edge,
    % regardless of indent (2*inner xsep = 7pt subtracted so .east hits \columnwidth).
    rt/.style        ={text width={\columnwidth-#1*\ind-7pt}},
    % Fills are luminance-separated (greyscale-safe) as well as Okabe-Ito hued
    % (colourblind-safe): substitution darkest, rule-based medium, assumed lightest.
    subst/.style     ={box, fill=otblue!46},
    rulebased/.style  ={box, fill=otteal!31},
    assumed/.style   ={box, fill=otgray!11},
    % "stated" highlight: distinguished from an ordinary border by BOTH a much
    % wider stroke (greyscale-safe, hue-independent) and the orange hue (colour).
    stated/.style    ={draw=otorange!85!black, line width=1.5pt},
    edge/.style={draw=otgray, line width=0.6pt, -{Stealth[length=1.4mm]}},
    sw/.style={draw=otgray!70, rounded corners=1pt, minimum width=3mm,
               minimum height=2.4mm, inner sep=0pt},
  ]
    \def\ind{2mm}    % indent per call-nesting level
    \def\g{1mm}      % uniform gap between consecutive cells

    % Each cell is chained a fixed gap \g below the previous cell's bottom edge
    % (so the white space between cells is identical regardless of cell height),
    % and shifted horizontally by its change in call-nesting depth (+/-\ind).
    % Contributing children of a substitution box carry their local constant
    % (c_i): every c_i in a box's formula maps to exactly one child.
    \node[rulebased, stated, rt=0] (ks)   at (0,0)
      {\ksfnbf{kanellakis\_smolka}~ (Alg.~\labelcref{algorithm:kanellakis_smolka}, \Cref{lemma:kanellakis_smolka_time_complexity}):~$\BigO\bigl(\sum_{s\in\States}|\Labeling(s)| + n\,(m{+}n) + 1\bigr)$};
    \node[rulebased, stated, rt=1] (pp)   at ([xshift=\ind,yshift=-\g]ks.south west)
      {\ksfnbf{preprocess}~ (Alg.~\labelcref{algorithm:preprocess}, \Cref{lemma:preprocessing_step_complexity}):~$\BigO\bigl(\sum_{s\in\States}|\Labeling(s)| + m + n + 1\bigr)$};
    \node[subst, rt=2] (bkp)              at ([xshift=\ind,yshift=-\g]pp.south west)
      {\ksfnbf{build\_key\_partition}~{\normalfont(Alg.~\labelcref{algorithm:preprocess}, ll.~1--3)}:~$\BigO(n)$};
    \node[subst, rt=1] (ksrec)            at ([xshift=-\ind,yshift=-\g]bkp.south west)
      {\ksfnbf{kanellakis\_smolka\_rec}~{\normalfont(Alg.~\labelcref{algorithm:kanellakis_smolka}, ll.~2--4)}\\ $c = 2c_1{+}c_2{+}50$;\quad $\BigO\bigl((n{-}|\pi|)(m{+}n){+}m{+}n{+}1\bigr)$};
    \node[rulebased, stated, rt=2] (split) at ([xshift=\ind,yshift=-\g]ksrec.south west)
      {\ksfnbf{split\_block}~ (Alg.~\labelcref{algorithm:kanellakis_smolka}, l.~3, \Cref{lemma:bimap_partition_operations}):~$\BigO(n)$~ $(c_2)$};
    \node[rulebased, stated, rt=2] (fs)   at ([xshift=0,yshift=-\g]split.south west)
      {\ksfnbf{find\_splitter}~ (Alg.~\labelcref{algorithm:find_splitter}, \Cref{lemma:find_splitter_complexity}):~$\BigO(m + n + 1)$~ $(c_1)$};
    \node[subst, rt=3] (fsrec)            at ([xshift=\ind,yshift=-\g]fs.south west)
      {\ksfnbf{find\_splitter\_rec}~{\normalfont(Alg.~\labelcref{algorithm:find_splitter}, ll.~1--7)}:~$c = 25 + c'$;\quad $\BigO(m + |\pi|)$};
    \node[rulebased, rt=4] (fsblock)      at ([xshift=\ind,yshift=-\g]fsrec.south west)
      {\ksfnbf{find\_splitter\_block}~{\normalfont(Alg.~\labelcref{algorithm:find_splitter}, ll.~2--6)}:~$\BigO\bigl(\sum_{s\in B}\outgoingdegree(s)\bigr)$~ $(c')$};
    \node[subst, rt=5] (fsblockrec)       at ([xshift=\ind,yshift=-\g]fsblock.south west)
      {\ksfnbf{find\_splitter\_block\_rec}~{\normalfont(Alg.~\labelcref{algorithm:find_splitter}, ll.~3--6)}\\ $c = 3c_1{+}4c_2{+}50$;\quad $\BigO\bigl(\sum_{s\in B}\outgoingdegree(s)\bigr)$};
    \node[assumed, rt=6] (cmpA)           at ([xshift=\ind,yshift=-\g]fsblockrec.south west)
      {\ksfnbf{cmp\_sets}:~$\BigO(\mathrm{size})$, assumed~ $(c_2)$};
    \node[rulebased, rt=6] (idsplit)      at ([xshift=0,yshift=-\g]cmpA.south west)
      {\ksfnbf{identify\_splitter}~{\normalfont(Alg.~\labelcref{algorithm:find_splitter}, ll.~4--5)}:~$\BigO\bigl(\sum_{s\in B}\outgoingdegree(s,a) + 1\bigr)$~ $(c_1)$};
    \node[subst, rt=7] (idsplitrec)       at ([xshift=\ind,yshift=-\g]idsplit.south west)
      {\ksfnbf{identify\_splitter\_rec}~{\normalfont(Alg.~\labelcref{algorithm:find_splitter}, l.~5)}\\ $c = c_1{+}c_2{+}c_3{+}30$;\quad $\BigO\bigl(|B|+\sum_{s\in B}\outgoingdegree(s,a)\bigr)$};
    \node[assumed, rt=8] (cmpB)           at ([xshift=\ind,yshift=-\g]idsplitrec.south west)
      {\ksfnbf{cmp\_sets}:~$\BigO(\mathrm{size})$, assumed~ $(c_2)$};
    \node[assumed, rt=8] (insB)           at ([xshift=0,yshift=-\g]cmpB.south west)
      {\ksfnbf{insert\_set}:~$\BigO(1)$, assumed~ $(c_3)$};
    \node[rulebased, stated, rt=8] (gob)  at ([xshift=0,yshift=-\g]insB.south west)
      {\ksfnbf{get\_outgoing\_blocks}~ (\Cref{section:rule_based_methods}):~$\BigO\bigl(\outgoingdegree(s,a) + 1\bigr)$~ $(c_1)$};
    \node[subst, stated, rt=9] (gobrec)   at ([xshift=\ind,yshift=-\g]gob.south west)
      {\ksfnbf{get\_outgoing\_blocks\_rec}~ (\Cref{example:get_outgoing_blocks_rec})\\ $c = c_1{+}c_2{+}20$;\quad $\BigO(\outgoingdegree(s,a){+}1)$};
    \node[rulebased, stated, rt=10] (fblk) at ([xshift=\ind,yshift=-\g]gobrec.south west)
      {\ksfnbf{find\_block}~ (\Cref{lemma:bimap_partition_operations}):~$\BigO(1)$~ $(c_1)$};
    \node[assumed, rt=10] (insA)          at ([xshift=0,yshift=-\g]fblk.south west)
      {\ksfnbf{insert\_set}:~$\BigO(1)$, assumed~ $(c_2)$};

    % edges: parent -> child, elbow routed inside the indent
    \foreach \p/\c in {ks/pp, ks/ksrec, pp/bkp, ksrec/split, ksrec/fs,
                       fs/fsrec, fsrec/fsblock, fsblock/fsblockrec,
                       fsblockrec/cmpA, fsblockrec/idsplit, idsplit/idsplitrec,
                       idsplitrec/cmpB, idsplitrec/insB, idsplitrec/gob,
                       gob/gobrec, gobrec/fblk, gobrec/insA}
      \draw[edge] ([xshift=0.4mm]\p.south west) |- (\c.west);

    % legend (stacked vertically to stay within one column)
    \node[sw, fill=otblue!46, anchor=north west] (l1) at ([xshift={-10*\ind},yshift=-2.5mm]insA.south west) {};
    \node[anchor=west] (l1t) at (l1.east) {\;substitution (recursive; explicit constant $c$)};
    \node[sw, fill=otteal!31, anchor=north west] (l2) at ([yshift=-1mm]l1.south west) {};
    \node[anchor=west] (l2t) at (l2.east) {\;rule-based (non-recursive; no constant)};
    \node[sw, fill=otgray!11, anchor=north west] (l3) at ([yshift=-1mm]l2.south west) {};
    \node[anchor=west] at (l3.east) {\;assumed data-structure bound};
  \end{tikzpicture}

  \caption{%
    High-level structure of the mechanized time-complexity proof of Kanellakis--Smolka.
    Each box is one complexity lemma; an edge $P \to Q$ means the bound for $P$ is obtained by composing that of $Q$, following the algorithm's call structure (indentation shows call-nesting depth).
    The colour marks the method: \emph{substitution} lemmas (recursive) fix a constant $c$ before an induction; \emph{rule-based} lemmas (non-recursive) run \texttt{complexity\_auto} and compose the boxes below without introducing a constant.
    Each box is annotated with its $\BigO$ size measure. Substitution boxes additionally carry the constant $c$, which is a sum of the constants of its children (each child is tagged with the matching $c_i$) plus a fixed per-step overhead.
    The \textcolor{otorange!85!black}{orange-bordered} boxes are stated as numbered results or worked out as examples in the paper; the rest appear only in the accompanying development~\cite{rocq_code_time_complexity_2026}.
    A reference (Alg.~$n$, ll.~$i$--$j$) points to the pseudocode lines each box realises.%
  }
  \label{figure:ks_complexity_structure}
\end{figure}

In \Cref{figure:ks_complexity_structure} we present the top level of the time complexity proof of the Kanellakis-Smolka algorithm.
Our final result is that the algorithm for LTSs has time complexity $\BigO(m \cdot n)$, as established in~\cite{ccs_expressions_finite_state_processes_and_three_problems_of_equivalence}.
We prove a total of 60 time complexity lemmas in Rocq, of which 29 (mostly) use the rule-based method, 16 use the substitution method, and 15 are trivial.
The 16 substitution-method lemmas correspond closely to the recursively defined subroutines, such as the list recursions inside $\mathit{preprocess}$ and $\mathit{find\_splitter}$.
For example, the bound for the refinement loop of $\mathit{kanellakis\_smolka\_rec}$ is proven by well-founded induction on the refinement order after introducing the constant $c = 2c_1 + c_2 + 50$, where $c_1$ and $c_2$ come from the complexity lemmas of $\mathit{find\_splitter}$ and the split\_block operation (\Cref{lemma:bimap_partition_operations}); the induction leaves a linear arithmetic goal in these constants that is closed automatically.
Non-recursive functions on top of the recursive ones, e.g., $\mathit{find\_splitter}$ itself, the data-structure operations, and $\mathit{kanellakis\_smolka}$, are mostly handled by the rule-based method over the lemmas below it.

The proof sketches below manipulate expressions like $\sum_{s' \in B} \BigO(\dots)$ as if big-O sums could be rewritten equationally, but in Rocq this is not an identity between big-O statements.
A sum over a block is a fold over the corresponding list, and a bound on it is proven by induction on that list: each step peels off one summand and substitutes the per-element bound by the setoid rewriting of \Cref{section:substitution_method}, with the constant fixed once at the start of the induction (as indicated in \Cref{figure:ks_complexity_structure}).
A complexity in two size parameters, such as $m + n$, is a complexity function on a pair, and its two components are bounded independently.

We now first analyze the complexity of the preprocessing phase, and then we analyze the main loop and the full algorithm.

\subsection{Preprocessing phase} %Section 8.2

\label{section:preprocessing_phase}

In the preprocessing step, we group the states of the input MKS by their atomic propositions $\Labeling(s)$ and outgoing labels $\outgoinglabels(s)$, like in \Cref{figure:mks_all_example}.
The BiMap Partition does not allow us to do this fast enough.
We therefore introduce an auxiliary \defname{Key Partition}, which groups the elements by a key function, allowing efficient insertion of elements by their key.
It is, however, not suitable to efficiently split blocks.
\begin{definition}[Key Partition]
\label[definition]{definition:key_partition}
    Let $t, k$ be types.
    A \defname{Key Partition} is a pair $(\mathit{key}, \mathit{map})$ where $\mathit{key} : t \rightarrow k$ is a key function and $\mathit{map} : k \rightarrow 2^t$ is a finite \defname{block map} that assigns a set of elements to each key. It satisfies two invariants: (1)~every block is non-empty, i.e., $\mathit{map}(\kappa) \neq \emptyset$ for all $\kappa \in \mathrm{dom}(\mathit{map})$; and (2)~every stored element is stored under its own key, i.e., $\mathit{key}(x) = \kappa$ for all $\kappa \in \mathrm{dom}(\mathit{map})$ and $x \in \mathit{map}(\kappa)$.
\end{definition}
The blocks $\{ \mathit{map}(\kappa) \mid \kappa \in \mathrm{dom}(\mathit{map}) \}$ form a partition $\pi$ of $\partitionedset{\pi} = \bigcup_{\kappa \in \mathrm{dom}(\mathit{map})} \mathit{map}(\kappa)$, and by the invariants $x \inducedrelation{\pi} x'$ iff $\mathit{key}(x) = \mathit{key}(x')$. See \Cref{figure:mks_all_example} for an example.
\begin{lemma}
\label[lemma]{lemma:key_partition_operations}
    The components of Key Partition have the following running times.
    \begin{itemize}
        \item Adding an element $x$ without breaking the invariant takes the time required for computing $key(x)$, performing a dictionary lookup and carrying out a set insertion.

        \item A Key Partition can be converted to a BiMap Partition, preserving the induced relation $\inducedrelation{\pi}$, in $\BigO(n)$ time.
    \end{itemize}
\end{lemma}

To avoid reproving the same properties for both partition data structures, we define them using Rocq typeclasses, roughly following the design of the \texttt{stdpp} library~\cite{efficient_extensional_and_generic_finite_maps_in_coq_stdpp}.

The $\mathit{preprocess}$ algorithm
is described in \Cref{algorithm:preprocess}, where the $\mathbf{foreach}$ loop is implemented in Rocq by converting $\States_G$ to a list and recursing on it.
\begin{algorithm}[ht]
\label{algorithm:preprocess}
    \caption{$\mathit{preprocess}(G)$}
    $\pi_{\mathit{pre}} := $ empty Key Partition with key function $key(s) := (\Labeling_G(s), \outgoinglabels_G(s))$ \;
    \ForEach{$s \in \States_G$}{
        add $s$ to $\pi_{\mathit{pre}}$ maintaining the Key Partition invariant \;
    }
    \Return $\pi_{\mathit{pre}}$ converted to BiMap Partition \;
\end{algorithm}

In Rocq, this algorithm is represented as a timed algorithm that adheres to the running time model from \Cref{section:running_time_model}.
Below we show  how this is done, defining the loop in $\mathit{preprocess}$ (\Cref{algorithm:preprocess}) using recursion, and adding the time units.
\begin{MintedVerbatim}[commandchars=\\\{\}]
\PYG{k+kn}{Fixpoint} \PYG{n}{build\PYGZus{}key\PYGZus{}partition}
    \PYG{o}{(}\PYG{n}{key\PYGZus{}f} \PYG{o}{:} \PYG{n}{t} \PYG{o}{\PYGZhy{}\PYGZgt{}} \PYG{n}{timed} \PYG{n}{k}\PYG{o}{)} \PYG{o}{(}\PYG{n}{l} \PYG{o}{:} \PYG{n}{list} \PYG{n}{t}\PYG{o}{)}
\PYG{o}{:} \PYG{n}{timed} \PYG{o}{(}\PYG{n}{key\PYGZus{}partition} \PYG{n}{t} \PYG{n}{k}\PYG{o}{)} \PYG{o}{:=}
    \PYG{o}{+=} \PYG{l+m+mi}{2}\PYG{o}{;}
    \PYG{k}{match} \PYG{n}{l} \PYG{k}{with}
    \PYG{o}{|} \PYG{n}{nil} \PYG{o}{=\PYGZgt{}}
        \PYG{o}{+=} \PYG{l+m+mi}{2}\PYG{o}{;} \PYG{n}{result} \PYG{o}{\PYGZlt{}\PYGZhy{}} \PYG{n}{empty\PYGZus{}key\PYGZus{}partition} \PYG{n}{key\PYGZus{}f}\PYG{o}{;}
        \PYG{o}{+=} \PYG{l+m+mi}{1}\PYG{o}{;} \PYG{o}{\PYGZlt{}==} \PYG{n}{result}
    \PYG{o}{|} \PYG{n}{cons} \PYG{n}{x} \PYG{n}{xs} \PYG{o}{=\PYGZgt{}}
        \PYG{o}{+=} \PYG{l+m+mi}{3}\PYG{o}{;} \PYG{n}{rec} \PYG{o}{\PYGZlt{}\PYGZhy{}} \PYG{n}{build\PYGZus{}key\PYGZus{}partition} \PYG{n}{key\PYGZus{}f} \PYG{n}{xs}\PYG{o}{;}
        \PYG{o}{+=} \PYG{l+m+mi}{3}\PYG{o}{;} \PYG{n}{result} \PYG{o}{\PYGZlt{}\PYGZhy{}} \PYG{n}{add\PYGZus{}to\PYGZus{}key\PYGZus{}partition} \PYG{n}{rec} \PYG{n}{x}\PYG{o}{;}
        \PYG{o}{+=} \PYG{l+m+mi}{1}\PYG{o}{;} \PYG{o}{\PYGZlt{}==} \PYG{n}{result}
    \PYG{k}{end}\PYG{o}{.}
\end{MintedVerbatim}

For further details of the implementation in Rocq, see~\cite{rocq_code_time_complexity_2026}.

\begin{lemma}
\label[lemma]{lemma:preprocessing_step_complexity}
    \Cref{algorithm:preprocess} ($\mathit{preprocess}$) has the following complexity, where $G$ is the input MKS with $m$ transitions and $n$ states.
    \[
        \textindisplaystyle \projtime \circ \mathit{preprocess} = \GenBigO \left( G \boundinbigo \sum_{s \in \States} |\Labeling(s)| + m + n + 1 \right)
    \]
\end{lemma}
\begin{proof}[Proof Sketch]
    Constructing an empty key partition (line 1) takes $\BigO(1)$ time.
    Adding an element to the key partition takes as long as it takes to compute $key(s)$ (by \Cref{lemma:key_partition_operations}), which is $\BigO(|\Labeling(s)| + \outgoingdegree(s) + 1)$ (by \Cref{lemma:mks_representation_operations}).
    Thus, the $\mathbf{foreach}$ loop takes in total:
    \[
        \textindisplaystyle \sum_{s \in \States} \BigO \left( |\Labeling(s)| + \outgoingdegree(s) + 1 \right) = \BigO \left( \sum_{s \in \States} |\Labeling(s)| + m + |\States| + 1 \right)
    \]
    Finally, converting $\pi_{\mathit{pre}}$ to a BiMap Partition takes $\BigO \left( n_{\pi_{\mathit{pre}}} \right) = \BigO(n)$ (by \Cref{lemma:key_partition_operations}). \qedhere
\end{proof}
Compared to the complexity stated in~\cite{ccs_expressions_finite_state_processes_and_three_problems_of_equivalence}, this adds the first term $\sum_{s \in \States} |\Labeling(s)|$.
This is the total number of atomic propositions associated with the states due to our generalization to MKS.
For LTS, $L(s) = \emptyset$ for all states, so the original complexity is recovered.

\subsection{Time complexity of the full algorithm} %Section 8.3
\label{section:kanellakis_smolka_time_complexity}

We now analyze the complexity of the full \Cref{algorithm:kanellakis_smolka}. The $\mathit{find\_splitter}$ algorithm is the main component of the loop, which is given in pseudo-code as follows. The $\mathbf{foreach}$ loop and set comprehensions are implemented using recursion.
\begin{algorithm}[ht]
\label{algorithm:find_splitter}
    \caption{$\mathit{find\_splitter}(G, \pi)$}
    \ForEach{$B \in \pi$}{
        $s := \mathit{choose}(B)$ \;
        \ForEach{$a \in \outgoinglabels_G(s)$}{
            $U := \{ B'' \in \pi \mid s \transition{a} B'' \}$ \;
            $B' := \{ s' \in B \mid \{ B'' \in \pi \mid s' \transition{a} B'' \} \neq U \}$ \;
            \lIf{$B' \neq \emptyset$}{
                \Return $\mathit{Some}((B, B'))$
            }
        }
    }
    \Return $\mathit{None}$ \;
\end{algorithm}

\begin{lemma}
\label[lemma]{lemma:find_splitter_complexity}
    \Cref{algorithm:find_splitter} ($\mathit{find\_splitter}$) has the following complexity, where $G$ is the input MKS with $m$ transitions and $n$ states, and $\pi$ is the initial partition.
    \[
        \textindisplaystyle \projtime \circ \mathit{find\_splitter} = \GenBigO(G, \pi \mid \Inv{G}{\pi} \boundinbigo m + n + 1)
    \]
\end{lemma}
\begin{proof}[Proof Sketch]
  The structure of the algorithm can be found in \Cref{figure:ks_complexity_structure}. Computing a set of the form $\{ B'' \in \pi \mid s' \transition{a} B'' \}$ as in ll.$4$-$5$ is done by $\mathit{get\_outgoing\_blocks}$ (\Cref{example:get_outgoing_blocks}) and  takes $\BigO(\outgoingdegree(s', a) + 1)$ time.
So $B'$ in l.$5$ ($\mathit{identify\_splitter}$) can be computed in: $\sum_{s' \in B} \BigO \left( \outgoingdegree(s', a) + 1 \right)$.

This equals $\BigO \left( \sum_{s' \in B} \outgoingdegree(s', a) + |B| + 1 \right)$. Since all states of $B$ share the same outgoing labels $\outgoinglabels(B)$ (invariant~(I4)) and we iterate only over $a \in \outgoinglabels(B)$ rather than all $a \in \Actions$, we can exploit that $\outgoingdegree(s', a) \geq 1$ for every $s' \in B$, dissipating the term $|B|$, so our earlier bound can be simplified to $\BigO \left( \sum_{s' \in B} \outgoingdegree(s', a) + 1 \right)$. (This is needed, because $|B|$ would otherwise accumulate in the final complexity.)

The resulting complexity of $\mathit{find\_splitter}$ is as follows, where the intermediate  steps are realized in Rocq by induction over the block and label lists as indicated in \Cref{figure:ks_complexity_structure}.
    \begin{flalign*}
        &~ \textindisplaystyle \sum_{B \in \pi} \sum_{a \in \outgoinglabels(B)} \BigO \left( \sum_{s' \in B} \outgoingdegree(s', a) + 1 \right) & \\
        = &~ \textindisplaystyle \sum_{B \in \pi} \BigO \left( \sum_{s' \in B} \sum_{a \in \outgoinglabels(B)} \outgoingdegree(s', a) + |\outgoinglabels(B)| + 1 \right) & \\
        = &~ \textindisplaystyle \BigO \left( \sum_{B \in \pi} \sum_{s' \in B} \outgoingdegree(s') + |\pi| + 1 \right) = \BigO \left( m + n + 1 \right) \qedhere
    \end{flalign*}

\end{proof}

This allows us to establish the complexity of the algorithm.
\begin{theorem}
\label[theorem]{lemma:kanellakis_smolka_time_complexity}
\Cref{algorithm:kanellakis_smolka} ($\mathit{kanellakis\_smolka}$) has the following complexity, where $G$ is the input MKS with $m$ transitions and $n$ states. \ \ $\textindisplaystyle \projtime \circ \mathit{kanellakis\_smolka} =$
$$\GenBigO \left( G \mid m, n \geq 1 \boundinbigo \sum_{s \in \States} |\Labeling(s)| + n \cdot (m + n) + 1 \right)$$
\end{theorem}
\begin{proof}[Proof Sketch]
  We can only iterate the $\mathbf{while}$ loop $n$ times,
    so the partition refinement loop takes $n \cdot \BigO(m + n + 1) = \BigO(n \cdot (m + n) + 1)$ time if $n \geq 1$.
    Adding the running time of $\mathit{preprocess}$, this gives the correct complexity.
\end{proof}
If we restrict the inputs to Labeled Transition Systems, where $\Labeling(s) = \emptyset$ for all $s$, and assume that $m \geq n$, the complexity is $\BigO(m \cdot n)$ like in the original paper~\cite{ccs_expressions_finite_state_processes_and_three_problems_of_equivalence}.
\begin{corollary}
\label[corollary]{lemma:kanellakis_smolka_time_complexity_lts}
If we restrict to LTSs (with $m$ transitions and $n$ states), \Cref{algorithm:kanellakis_smolka} has the following complexity.
$$\GenBigO \left( G \mid \mathit{IsLTS}(G) \land m \geq n \geq 1 \boundinbigo m \cdot n + 1 \right)$$
\end{corollary}

\section{Conclusions \& Future Work}
\label{section:conclusion}
We have formalized methods for analyzing the multivariate asymptotic time complexity of algorithms in Rocq, based on existing running-time models~\cite{a_machine_checked_proof_of_the_average_case_complexity_of_quicksort_in_coq,a_coq_library_for_internal_verification_of_running_times,automatic_complexity_analysis}. The methods consist of inference rules that prove and compose big-O complexity claims, together with support for the substitution method where the rules do not apply.
We have also formalized, and proven correct, the Kanellakis-Smolka algorithm, and we have used our methods to prove its asymptotic time complexity.
We can conclude that our methods for \emph{composing} complexity lemmas are effective for an algorithm built from many subprocedures and data structures, whose analysis relies on their individual complexities---composed directly at the level of big-O, rather than first synthesizing exact costs as in time-credit and cost-synthesis approaches.
The resulting proof structure mimics that of typical proofs on paper.
The \textsc{GEN-CONST} and \textsc{GEN-LINEAR} rules, which re-target an existing complexity lemma to a different size measure, were particularly useful for this.
The \texttt{complexity\_auto} tactic we developed using the Ltac language and typeclasses reduces the manual effort required in the proof.

Pen-and-paper descriptions and complexity proofs~\cite{the_algorithmics_of_bisimilarity,ccs_expressions_finite_state_processes_and_three_problems_of_equivalence} skip many details, making subtle issues easy to miss.
Our formalized proof uncovered such an issue in a first implementation that broke the time bound, forcing us to modify the preprocessing step and add property (I4) to the invariant (\Cref{section:kanellakis_smolka_time_complexity}).
This again demonstrates the value of machine-checked complexity proofs for catching errors.

We have used the approach of directly writing the algorithm in Gallina. As a consequence, one needs to define an informal running time model and manually insert $\pluseq{}$ annotations.
This could be automated, for instance with the work of McCarthy et al.~\cite{a_coq_library_for_internal_verification_of_running_times}.

A fundamental restriction, discussed in \Cref{section:rule_based_methods}, is that the rule-based method does not cover recursion, so each recursively defined function still needs a substitution-method lemma with explicit constants.
This is analogous to pen-and-paper proofs, where an exact cost is also typically needed only for the recurrences, not for the surrounding composition.
Reasoning about the \texttt{fix} combinator at the level of big-O directly seems hard; recursion schemes such as \texttt{map} or \texttt{fold} with pre-proven complexity lemmas would let more functions be handled by the rule-based method.

We have not investigated more advanced topics such as the Master's theorem or amortized complexity, which are needed for the ``process-the-smaller-half'' bisimulation algorithms~\cite{three_partition_refinement_algorithms,an_efficient_algorithm_for_branching_bisimulation_and_stuttering_equivalence,an_o_m_log_n_algorithm_for_branching_bisimilarity_on_labelled_transition_systems,a_state_based_o_m_log_n_partitioning_algorithm_for_branching_bisimilarity}.
Our definitions should accommodate the Master's theorem: for merge sort one proves $\mathit{merge\_sort} = \BigO(T)$ with $T(n) = 2T(\lceil n/2 \rceil) + n + 1$ by the substitution method, leaving the program-free obligation $T = \BigO(n \cdot \log(n))$---dischargeable by hand or by a Rocq analogue of Eberl's \texttt{real\_asymp}~\cite{Eberl2019,Eberl2021}---and concludes via \textsc{COMPAT}.

\bibliography{bibliography}

\end{document}